\documentclass[11pt,a4paper]{article}

\usepackage[T1]{fontenc}
\usepackage[utf8]{inputenc}
\usepackage{lmodern}
\usepackage{amsmath,amssymb}
\usepackage[a4paper,left=22mm,right=22mm,top=23mm,bottom=25mm,headheight=14pt,headsep=7mm]{geometry}
\usepackage{microtype}
\usepackage{graphicx}
\usepackage{array,tabularx}
\usepackage[font=small,labelfont=bf,justification=justified,singlelinecheck=false]{caption}
\usepackage[numbers,square]{natbib}
\usepackage{xurl}
\usepackage{xcolor}
\usepackage{fancyhdr}
\usepackage{titlesec}
\usepackage{makeidx}
\usepackage{multicol}
\makeindex
\usepackage{hyperref}
\usepackage{bookmark}

\definecolor{linkblue}{RGB}{20,59,94}
\hypersetup{
  colorlinks=true,linkcolor=linkblue,citecolor=linkblue,urlcolor=linkblue,
  pdftitle={Elemental and Isotopic Analysis with Negative Muons},
  pdfauthor={Michael W. Heiss},
  pdfsubject={Standalone author version of Chapter 18 in Muon Science and Applications, edited by Douglas Bryman, forthcoming with Cambridge University Press},
  pdfkeywords={Muon Induced X-ray Emission (MIXE), Negative muons, Elemental analysis, Isotopic analysis, Muonic X-ray spectroscopy, Depth profiling, Nuclear capture, Muon disappearance lifetimes, Cultural heritage, Battery materials},
  pdfdisplaydoctitle=true,bookmarksnumbered=true
}
\titleformat{\section}{\large\bfseries}{\thesection}{0.65em}{}
\titleformat{\subsection}{\normalsize\bfseries}{\thesubsection}{0.65em}{}
\titlespacing*{\section}{0pt}{2.3ex plus 1ex minus .2ex}{1.1ex plus .2ex}
\titlespacing*{\subsection}{0pt}{1.9ex plus .7ex minus .2ex}{.7ex plus .2ex}


\title{Elemental and Isotopic Analysis with Negative Muons}
\author{Michael W. Heiss}
\date{12 December 2026}

\begin{document}
\thispagestyle{plain}
\pdfbookmark[0]{Elemental and Isotopic Analysis with Negative Muons}{title}
\begin{center}
{\LARGE\bfseries Elemental and Isotopic Analysis\\[2pt]with Negative Muons\par}
\vspace{9pt}
{\large Michael W. Heiss\par}
\vspace{5pt}
{\small Laboratory for Muon Spin Spectroscopy\\
Paul Scherrer Institute PSI, 5232 Villigen PSI, Switzerland\par}
\vspace{4pt}
{\small\href{mailto:michael.heiss@psi.ch}{michael.heiss@psi.ch}\quad
ORCID: \href{https://orcid.org/0009-0008-2282-9350}{0009-0008-2282-9350}\par}
\vspace{4pt}
{\small 12 December 2026\par}
\end{center}

\begingroup
\renewcommand{\thefootnote}{}
\footnotetext[0]{Standalone author version of Chapter 18 in \textit{Muon Science and Applications}, edited by Douglas Bryman, forthcoming with Cambridge University Press. \textcopyright{} 2026 Michael W. Heiss. This version is free to view and download for private research and study only.}
\endgroup

\begin{abstract}
Negative muons probe composition beneath surfaces and inside intact objects by combining momentum-dependent stopping with penetrating characteristic radiation. This chapter develops muon-induced X-ray emission (MIXE) from the formation of muonic atoms to quantitative elemental analysis. It connects beam definition, irradiation geometry, photon detection and event timing with spectral fitting, detector calibration and reference measurements. Transport calculations and calibrated response models relate measured intensities to composition and guide depth profiling and layer analysis. Muon tracking and muonic X-ray imaging add spatial information. Lead spectra illustrate isotope-ratio analysis through muonic X-ray line structure. Capture-product gamma rays and muon disappearance lifetimes provide complementary compositional information. Examples from archaeological artifacts, sealed containers, batteries and asteroid samples show how measurements answer specific material questions. The chapter guides signal selection, experiment design and the use of complementary methods.
\end{abstract}

\noindent{\small\textbf{Keywords:} Muon Induced X-ray Emission (MIXE); Negative muons; Elemental analysis; Isotopic analysis; Muonic X-ray spectroscopy; Depth profiling; Nuclear capture; Muon disappearance lifetimes; Cultural heritage; Battery materials.\par}
\vspace{7pt}

\section{Introduction}
\label{sec:introduction-scope}

Material that most needs elemental analysis\index{elemental analysis} is often least accessible: metal beneath corrosion or gilding, a sealed component, or an irreplaceable object. X-ray fluorescence (XRF)\index{X-ray fluorescence} and particle-induced X-ray emission (PIXE)\index{particle-induced X-ray emission} primarily probe surface and near-surface material, which may not represent the interior~\citep{Sottili2022_EPVXFUDU}. Even minimally invasive methods, such as laser-ablation inductively coupled plasma mass spectrometry (LA-ICP-MS)\index{mass spectrometry}, remove material, which may be unacceptable for such objects~\citep{Penanes2022_HZ35AZP9}. Neutron-based methods, such as prompt-gamma activation analysis\index{prompt-gamma activation analysis} and neutron resonance transmission\index{neutron resonance transmission analysis}, can probe the bulk, but generally offer limited depth selectivity and strongly nuclide-dependent sensitivity~\citep{Szentmiklósi2021_IQERXUHI,Noguere2007_NRTAPb}. Negative muons offer a distinctive combination of broad elemental sensitivity, non-destructive access to concealed material\index{non-destructive analysis}, selected isotope information\index{isotope analysis} and typically negligible residual sample activation. Varying their incident momentum shifts the stopping distribution\index{stopping distributions}, while energetic characteristic X-rays can escape from substantial depths, enabling depth-dependent analysis\index{depth profiling}. Depending on the sample and analytical question, these capabilities can provide otherwise inaccessible information or complement other techniques.

\begin{figure}[tbp]
\centering
\includegraphics[width=\textwidth]{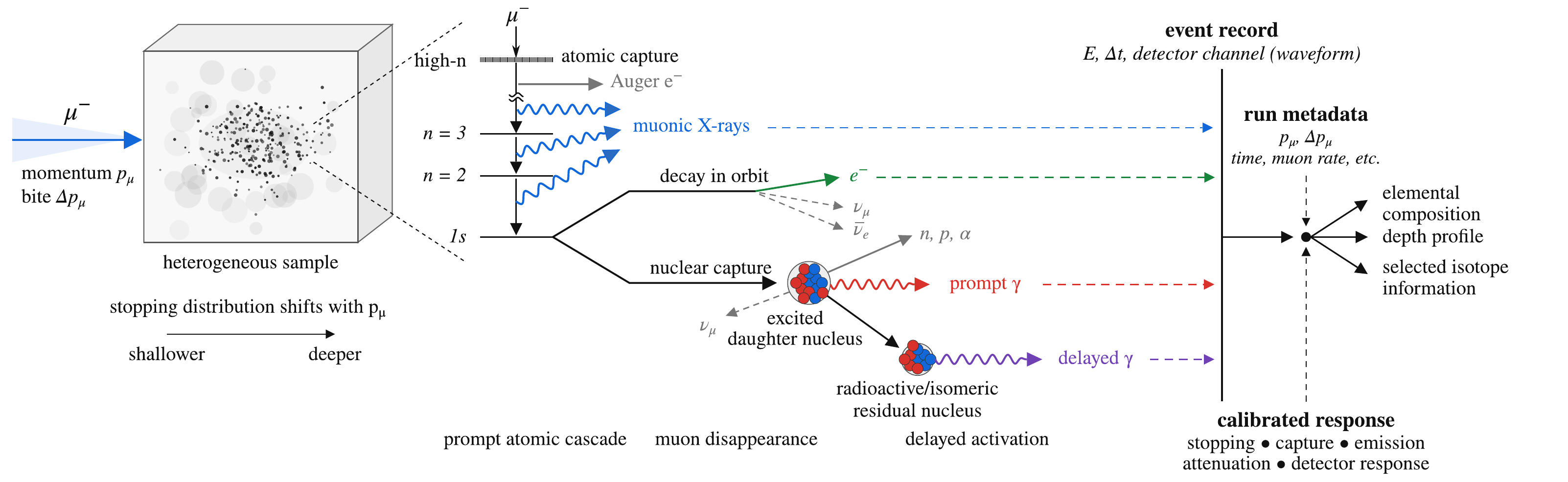}
\caption{Schematic overview of negative-muon material analysis. The truncated atomic cascade illustrates possible transitions, with Auger-electron emission generally favored at high principal quantum number \(n\) and radiative transitions at lower \(n\), while individual cascades do not necessarily follow every indicated step. Decay in orbit and nuclear capture are mutually exclusive outcomes for an individual muon. Not every nuclear capture produces all the particles and gamma rays shown. “Prompt” gamma rays are prompt relative to nuclear capture, not necessarily relative to muon arrival. Recorded observables and run metadata, together with calibrated or modeled response, support inference of elemental composition, depth profiles and selected isotope information.}\index{Auger emission}\index{decay in orbit}\index{nuclear capture!prompt gamma rays}
\label{fig:negative-muon-analysis-chain}

\end{figure}

After slowing in matter, a negative muon forms an excited muonic atom\index{muonic atoms} that emits characteristic muonic X-rays\index{muonic X-rays} during its atomic cascade\index{atomic cascades}. Muon-induced X-ray emission (MIXE)\index{muon-induced X-ray emission}\index{MIXE|see{muon-induced X-ray emission}} identifies elements from the energies of these lines, where standards and response models relate their intensities to composition~\citep{Ninomiya2012_9UCDATKK}. Effective muon lifetime\index{muon disappearance lifetimes} and radiation from nuclear capture\index{nuclear capture} provide complementary information: calibrated decay-electron time distributions\index{decay-electron timing} and activation-gamma intensities\index{nuclear capture!activation gamma rays} extend composition analysis beyond the X-ray spectrum (Section~\ref{sec:isotopic-analysis}). Figure~\ref{fig:negative-muon-analysis-chain} summarizes the signal-formation and analysis pathways, distinguishing recorded observables, run metadata and the calibrated or modeled response through which sample properties are inferred.

The measurement samples an extended three-dimensional region determined by beam properties, upstream material and sample geometry. Local atomic-capture fractions\index{atomic capture}, X-ray yields\index{muonic X-rays!line yields} and photon attenuation\index{photon attenuation} determine how different parts of this region contribute to the detected signal. Momentum scans\index{depth profiling!momentum scans} therefore provide depth-dependent, laterally averaged information\index{depth profiling}, where the spatial detail that can be distinguished depends on counting statistics and how well the sample geometry and signal response are known.

Fitting the isotope-dependent structure of muonic X-ray spectra\index{spectral fitting}\index{isotope analysis} has yielded ratios among the three major lead isotopes\index{lead!isotope ratios}~\citep{Ninomiya2019_68TD2EMN,Terada2024_DBGZPSIX}. Enriched silicon lifetime measurements and enriched palladium capture-product branching ratios provide isotope-specific response data for complementary approaches~\citep{Mizuno2025_V3JQGWVK,Niikura2024_N9LGXPKB}. However, determining an unknown isotope mixture through these channels remains challenging and requires both distinguishable signatures and calibrated isotope-dependent responses.

Early work progressed from elemental detection in bone at NASA's Space Radiation Effects Laboratory (SREL) in 1973, through quantitative analysis of homogeneous low-atomic-number materials at the Los Alamos Meson Physics Facility (LAMPF), to studies of archaeological ceramics and layered targets at the SIN facility in Villigen, Switzerland, now the High Intensity Proton Accelerator (HIPA) facility of the Paul Scherrer Institute (PSI)~\citep{Taylor1973_6TUBH7SU,Reidy1978_8NWW6YCN,Köhler1981_RU9SS6CC}. After these early studies, activity in material analysis slowed considerably for several decades, although occasional studies continued, including a 1995 study of calcium and phosphorus in human vertebral bone at TRIUMF in Canada~\citep{Hosoi1995_WWQ8X2TS}. Renewed programs at the Japan Proton Accelerator Research Complex (J-PARC) and ISIS's RIKEN--RAL facility in the United Kingdom subsequently developed depth-sensitive analysis of archaeological materials, with Japanese and Roman coins providing prominent demonstrations~\citep{Ninomiya2015_35P98KYU,Hampshire2019_62MR7IAC}. At the Muon Science Innovative Channel (MuSIC) in Osaka, Japan, non-destructive elemental and isotopic analysis\index{non-destructive analysis} has also been pursued, including lead isotope measurements in galena~\citep{Terada2024_DBGZPSIX}. At PSI, material analysis was taken up again in a dedicated MIXE program, with applications including the Kaiseraugst fibula\index{archaeological artifacts!Kaiseraugst fibula}\index{Kaiseraugst fibula|see{archaeological artifacts, Kaiseraugst fibula}} and the Mörigen meteorite-iron arrowhead\index{meteorites}\index{archaeological artifacts!Morigen arrowhead@Mörigen arrowhead}\index{Morigen arrowhead@Mörigen arrowhead|see{archaeological artifacts, Mörigen arrowhead}}~\citep{Biswas2023_PHCJXTA7,Hofmann2023_CSXMHZ5J}.

These facilities differ in their beam time structure: J-PARC and ISIS provide pulsed beams\index{muon beams!pulsed}, whereas TRIUMF, MuSIC and the Swiss Muon Source (S$\mu$S) at PSI operate with continuous beams\index{muon beams!continuous}. Pulsed beams provide an accelerator timing reference and intervals between pulses, while continuous beams can support individual-muon tagging\index{muon tagging} for event-by-event timing. At PSI, for example, the GermanIum Array for Non-destructive Testing (GIANT) uses plastic scintillators to tag individual muons and high-purity germanium (HPGe) detectors\index{high-purity germanium detectors}\index{HPGe|see{high-purity germanium detectors}} to record photon energies and times relative to these tags~\citep{Gerchow2023_3G2RDNKJ}.

Sections~\ref{sec:physical-processes}--\ref{sec:spectrum-to-composition} connect signal formation, measurement design and quantitative analysis. Depth and isotope methods follow in Sections~\ref{sec:depth-resolved-analysis} and~\ref{sec:isotopic-analysis}. Section~\ref{sec:representative-applications} presents applications to archaeological objects, the contents of sealed containers, layered systems such as batteries, and planetary materials. Section~\ref{sec:summary} discusses the strengths and limitations of negative-muon methods relative to other analytical techniques and the role of complementary measurements. Negative-muon spin rotation, relaxation and resonance (\(\mu^-\)SR) is outside the scope of the present elemental and isotopic analysis. For an introduction, see Amato and Morenzoni~\citep{Amato2024_7Z7PUEFG}.

\section{From An Incident Muon To Analytical Signals}
\label{sec:physical-processes}
The stopping point in the sample determines where a negative muon can initiate an analytical signal. The atomic capture process selects the emitting species, and the cascade supplies its characteristic X-rays. Subsequent decay or nuclear capture adds complementary time and energy information.

\subsection{Slowing And Stopping Of Negative Muons}
\label{sec:slowing-stopping}

An incident negative muon loses most of its kinetic energy through electronic excitation and ionization, while concurrent Coulomb scattering, predominantly from nuclei, changes its direction. The electronic stopping power generally increases as the muon slows, before turning over at low velocities where atomic binding and screening become important. Atomic capture typically occurs at kinetic energies of order tens of eV~\citep{Hartmann1990_5J5XHK3X}.

Stochastic energy loss produces range straggling\index{range straggling}, while multiple Coulomb scattering\index{multiple Coulomb scattering} adds lateral and angular spread, even for a hypothetical monoenergetic pencil beam. Together with the incident momentum distribution, beam profile and divergence, these processes generate a three-dimensional stopping distribution\index{stopping distributions}. In practice, this distribution is modeled using Monte Carlo particle-transport codes\index{Monte Carlo particle-transport} that account for the incident beam properties and the geometry, density and composition of the target and upstream materials. Combining the stopping distribution with local capture fractions, muonic X-ray emission per captured muon, photon attenuation and detection gives the signal response described in Section~\ref{sec:quantitative-elemental-analysis}.

\subsection{Formation Of Muonic Atoms}
\label{sec:muonic-atom-formation}

Once the muon is sufficiently slowed down, it binds to an atom in close proximity predominantly by ejecting an electron. Matching a hydrogenic muonic orbit to an electronic K-shell radius gives the useful rule-of-thumb value of \(n\sim\sqrt{m_\mu/m_e}\approx14\), where \(n\) is the principal quantum number. Capture involving more weakly bound electrons can populate higher levels as well. For cascade calculations, the distribution of the orbital-angular-momentum quantum number \(\ell=0,\ldots,n-1\) at a given \(n\) is commonly approximated by the statistical form \(P(\ell\mid n)=(2\ell+1)/n^2\)~\citep{Hartmann1990_5J5XHK3X}. This electromagnetic formation of the muonic atom\index{muonic atoms} is atomic capture\index{atomic capture}, while nuclear capture via the weak interaction may follow the cascade, predominantly from the muonic \(1s\) state, in competition with muon decay in orbit\index{decay in orbit}.

In mixtures, the initial populations of muonic atoms depend on how readily each element captures a slowing muon, as well as on atomic abundances. Relative per-atom capture probabilities\index{atomic capture!probabilities} are not generally proportional to atomic number \(Z\). Figure~\ref{fig:atomic-capture-muon-lifetimes}(a) illustrates empirical average capture weights normalized to oxygen. Chemical form and phase structure can affect these populations, and the chemical environment\index{chemical environment} can also alter the relative yields of cascade lines~\citep{Bergmann1981_WK6KQIGW}. A further consideration in hydrogen-containing materials is muon transfer\index{muon transfer} from hydrogen to higher-\(Z\) atoms after initial capture. Muonic hydrogen can approach other nuclei closely because it is electrically neutral without an electron shell and has a ground-state Bohr radius approximately 200 times smaller than that of ordinary hydrogen. Transfer can occur from excited states or from \(1s\), with probabilities depending on the muonic state and surrounding material. This contributes to the X-ray emission of the receiving elements and can change their cascade populations relative to direct capture~\citep{Thalmann1998_CR7NQNYC,Daniel1999_9LVENLSK}. The consequences for abundance calibration are developed in Section~\ref{sec:matrix-chemical-effects}.

\subsection{Atomic Cascade And Muonic X-Ray Emission}
\label{sec:muonic-x-ray-emission}

The excited muonic atom loses energy\index{atomic cascades} through radiation or Auger-electron emission\index{Auger emission}. The Auger channel opens when a transition releases enough energy to eject an available electron. Auger emission generally dominates the high-\(n\) part of the cascade, whereas radiative transitions become dominant at lower \(n\). This, together with refilling of electron vacancies, then determines the cascade pathways~\citep{Vogel1980_KTYMV9DH}. The cascade is normally too fast to resolve in routine muonic X-ray measurements and can be treated as prompt. Delays relative to muon arrival can nevertheless arise from slowing in low-density gases or from transfer between atoms~\citep{Hauser1998_RS3DJRUQ,Thalmann1998_CR7NQNYC}.

Transitions ending in \(n=1,2,3\) form the K, L and M series and K\(\alpha\) comprises the fine-structure pair of \(2p\rightarrow1s\). In the non-relativistic hydrogenic approximation with a point nucleus,
\begin{equation}
 E_{n_i\rightarrow n_f}\simeq
 \frac{\mu_{\mu A}}{m_e}hcR_\infty Z^2
 \left(\frac{1}{n_f^2}-\frac{1}{n_i^2}\right),
 \label{eq:muonic-transition-energy}
\end{equation}
where \(\mu_{\mu A}\) is the muon--nucleus reduced mass and \(R_\infty\) the Rydberg constant. The mass factor of approximately 200 and \(Z^2\) dependence explain the high energy scale. Precision line positions additionally require relativistic, screening and radiative corrections and a nuclear charge distribution. Reduced mass includes leading nuclear recoil, while electron refilling changes screening. In heavy nuclei the wavefunctions of the nucleus and the muon overlap, making finite size, nuclear polarization and non-spherical charge distributions important. The structure of the spectrum is further complicated by the fine, hyperfine and isotope structure~\citep{Kessler1975_653DW4N6,Antognini2020_UBQH2Z3U}.

The yield of a muonic X-ray line\index{muonic X-rays!line yields} is the mean number of photons emitted in that line per muon atomically captured by the emitting element~\citep{Hauser1998_RS3DJRUQ}. It depends on the population reaching its upper state and the fraction of departures from that state proceeding through the radiative transition. MuDirac\index{MuDirac}, a numerical Dirac-equation solver for muonic atoms, calculates transition energies and electric-dipole radiative rates that aid line assignment~\citep{Sturniolo2021_UBFKNSUS}. Predicting quantitative line yields is a separate task: it also requires competing radiative and Auger rates, electron refilling and cascade populations. An author-maintained preview dataset\index{muonic X-rays!preview dataset} combines calculated line energies with model cascade yields from the MOdern Code for CAscade (MOCCA)\index{MOCCA}\index{MOdern Code for CAscade|see{MOCCA}}\footnote{Pre-publication preview: \texttt{https://gitea.psi.ch/}\allowbreak\texttt{LMU/}\allowbreak\texttt{muonic\_xray\_dataset}, accessed 12 December 2026; a stable publication and data release are planned. Energies are post-processed from a patched MuDirac solver. MOCCA is a C++ rewrite of the muonic-atom cascade program of Akylas and Vogel~\citep{akylas_muonic_1978}, with revised transition-rate calculations and cascade propagation. Its state grid extends through \(n=20\), includes E1/E2/E3 radiative transitions, and gives model yields per captured muon for an initial angular-momentum population proportional to \(2\ell+1\).}. Relating model yields to measured detector counts additionally requires captured-muon fractions, photon attenuation and detection response.

Measured spectra complement these calculations. The reference catalog compiled by Zinatulina et al. from spectra measured at PSI supports line and background assignments~\citep{Zinatulina2018_8M55ZI7V}. A 2019 update revised heavy-element nuclear-gamma contamination and added Mo and Ru spectra measured at MuSIC~\citep{Zinatulina2019_FJCJTABK}.

Many low-\(Z\) K lines lie at tens of keV, while heavy-element lines reach MeV. Their penetration enables subsurface observation, although low-energy lines and long paths through dense material can be strongly attenuated. Candidate transitions are identified by their respective line centers and the conversion from intensities to compositions uses the spatial, capture, emission and detector response developed in Section~\ref{sec:quantitative-elemental-analysis}.

\subsection{Ground-State Disappearance And Nuclear Signals}
\label{sec:decay-nuclear-capture}

After reaching the \(1s\) state, the muon disappears through decay in orbit (DIO) or nuclear capture\index{nuclear capture}. The total disappearance rate\index{muon disappearance lifetimes} is
\begin{equation}
 \lambda_{\mathrm{dis}}=\tau_{\mathrm{dis}}^{-1}
 =\lambda_{\mathrm{DIO}}+\lambda_{\mathrm{cap}},
 \label{eq:muon-disappearance-rate}
\end{equation}
where \(\lambda_{\mathrm{DIO}}=Q/\tau_\mu\), with \(\tau_\mu\) the free-muon lifetime of \(2196.9811\pm0.0022\)~ns~\citep{ParticleDataGroup2025_Muon}. The Huff factor \(Q\) accounts for the reduction in available decay phase space due to binding, as well as time dilation and Coulomb distortion of the emitted electron. Calculated values of \(Q\) are tabulated by Suzuki et al.~\citep{Suzuki1987_5XHMP2QV}.

\begin{figure}[tbp]
\centering
\includegraphics[width=0.70\textwidth]{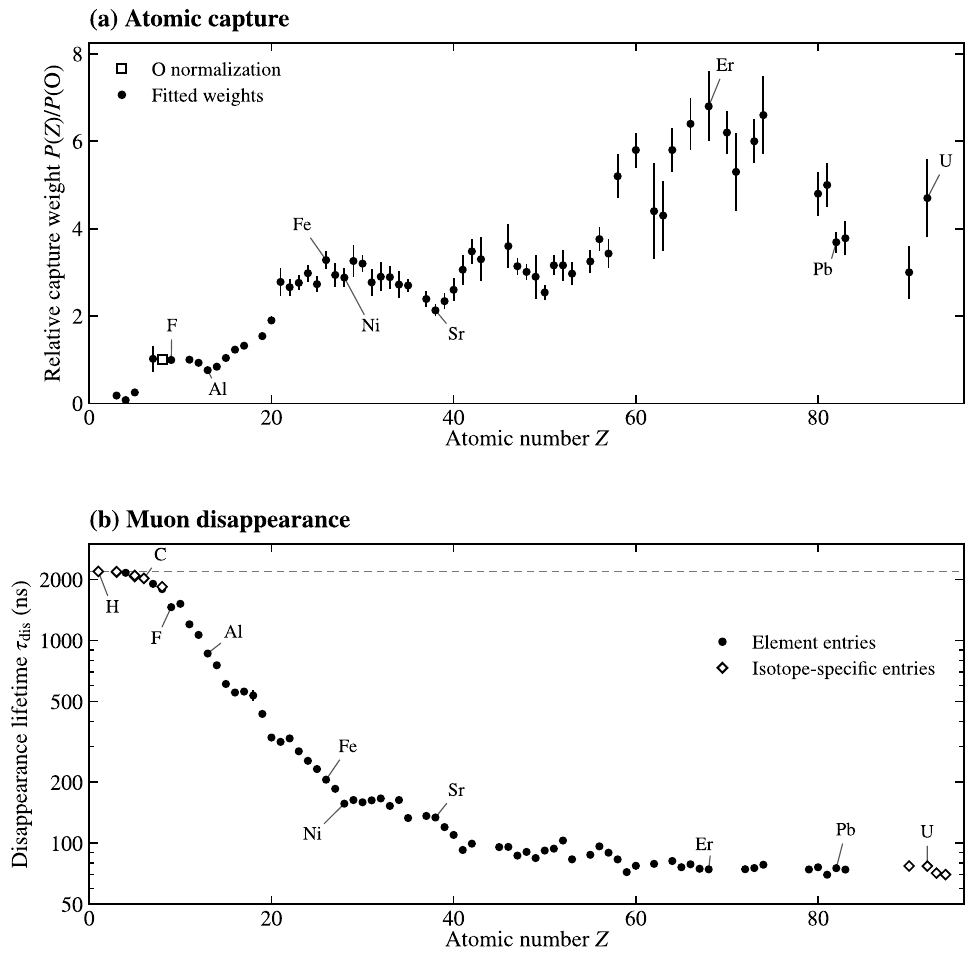}
\caption{Atomic capture and subsequent muon disappearance as functions of atomic number. (a) Average relative per-atom atomic-capture weights for homogeneous anhydrous solids, taken from Table~I of von Egidy and Hartmann~\citep{vonEgidy1982_TF95P7M2}. The open square marks the fixed oxygen normalization \(P(\mathrm{O})=1\). To estimate elemental capture fractions, these weights must be multiplied by the respective atomic abundances and the products normalized. Even within this class of materials, the actual capture weights can differ substantially from these averages. (b) Selected disappearance lifetimes from Tables~III--IV of Suzuki et al.~\citep{Suzuki1987_5XHMP2QV}, on a logarithmic vertical scale. Filled circles denote elemental entries without a specified mass number, while open diamonds denote explicitly isotope-specific entries. The dashed line indicates the free-muon lifetime. The hydrogen entry is subject to molecular effects, while the fluorine entry refers to the lower hyperfine state. Error bars in both panels reproduce the reported uncertainties. For a related presentation, see Amato and Morenzoni~\citep{Amato2024_7Z7PUEFG}.}
\label{fig:atomic-capture-muon-lifetimes}

\end{figure}

Nuclear capture depends strongly on atomic number \(Z\) and on nuclear structure, resulting in element- and isotope-dependent disappearance lifetimes, as illustrated in Figure~\ref{fig:atomic-capture-muon-lifetimes}(b). Each independent muonic-atom population decays exponentially, while transfer or hyperfine transitions can require coupled rate equations. These lifetime differences can be exploited in decay-electron timing\index{decay-electron timing} to distinguish constituents, as demonstrated for carbon in steel\index{carbon!in steel} (Section~\ref{sec:isotope-capture-lifetime}).

Given a parent nucleus of atomic number \(Z\) and mass number \(A\), nuclear capture, \(\mu^-+(A,Z)\rightarrow\nu_\mu+(A,Z-1)^*\), can leave the daughter nucleus excited, allowing neutron, charged-particle and gamma emission. Gamma rays from rapidly de-exciting nuclear states\index{nuclear capture!prompt gamma rays} are emitted almost immediately after nuclear capture, but their timing relative to the prompt muonic X-rays of the atomic cascade reflects the muonic-atom disappearance lifetime. Line energies help assign transitions in the initially formed daughter nucleus and in residual nuclei following particle emission. The same residual nucleus may be produced by capture on different parent isotopes. The intensities of these gamma-ray lines depend on which nuclei are produced, how their excited states are populated, and how they subsequently decay~\citep{Niikura2024_N9LGXPKB}.

Radioactive or isomeric residual nuclei can produce delayed gamma rays\index{nuclear capture!activation gamma rays}. The observed activity depends on their half-lives, the irradiation history and any subsequent decay-chain feeding. Timing cuts cannot completely separate muonic X-rays from nuclear-capture gamma rays, because some nuclear captures occur within the prompt window.

\subsection{Measured Signals And Analytical Uses}
\label{sec:analytical-observables}

Line energies and shapes help identify emitting atoms or nuclei. Peak areas, meaning the counts assigned to individual spectral lines, and time distributions can be related to composition through calibration and appropriate response models. Table~\ref{tab:analytical-observables} summarizes these observables, their analytical uses and the main factors needed for interpretation.

\begin{table}[tbp]
\centering
\caption{Principal measured quantities, their analytical uses, and the main factors governing their interpretation.}
\label{tab:analytical-observables}
\footnotesize
\setlength{\tabcolsep}{4pt}
\renewcommand{\arraystretch}{1.15}
\begin{tabularx}{\linewidth}{@{}p{0.20\linewidth}p{0.32\linewidth}X@{}}
\hline
\raggedright Measured quantity & \raggedright Analytical use & \raggedright Main factors in interpretation \tabularnewline
\hline
\raggedright Muonic X-ray energies, line shapes and peak areas &
\raggedright Element identification; isotope ratios from fitted spectral components; calibrated elemental composition and depth-dependent analysis from momentum scans (Sections~\ref{sec:quantitative-elemental-analysis}, \ref{sec:depth-resolved-analysis} and~\ref{sec:isotope-shifts}) &
\raggedright Energy calibration\index{calibration!energy}, line-shape modeling, spectral overlap and fitted-area correlations\index{spectral fitting!correlated peak areas}; atomic capture and transfer, cascade yields, spatial sampling, photon attenuation and detection efficiency. \tabularnewline[4pt]
\raggedright Decay-electron or selected capture-gamma time distributions &
\raggedright Muon disappearance lifetimes; separation of constituents with distinct time constants, as in carbon-containing steel (Section~\ref{sec:isotope-capture-lifetime}) &
\raggedright Timing response, overlapping lifetimes, backgrounds, transfer or hyperfine kinetics and nuclear feeding; composition also requires capture fractions and detection response. \tabularnewline[4pt]
\raggedright Capture-gamma energies and peak areas &
\raggedright Transitions in daughter and residual nuclei; information on parent composition with calibrated responses (Section~\ref{sec:isotope-specific-gamma-rays}) &
\raggedright Different parent isotopes can produce the same residual nucleus; production branches, nuclear feeding, gamma branching and detector response must be constrained. \tabularnewline[4pt]
\raggedright Activation-gamma energies and time-dependent count rates &
\raggedright Capture-product identification and production yields; composition estimates with calibration (Section~\ref{sec:isotope-specific-gamma-rays}) &
\raggedright Product half-lives, irradiation and counting history, production and decay branches, and detection efficiency. \tabularnewline
\hline
\end{tabularx}
\end{table}

\section{Designing And Performing The Measurement}
\label{sec:experimental-implementation}

The physical processes described above become analytically useful only when muons stop in the intended region and the emitted radiation can be observed. For many intact or sealed objects, the sample dimensions, internal structure and accessibility impose constraints on the measurement. The beam and surrounding apparatus must therefore be adapted to the sample, while reference and background measurements provide the basis for interpreting the recorded signals. Muon-induced activation can also contribute gamma rays after irradiation~\citep{Kudo2019_8FZIW55X}, but residual activity is generally low under typical MIXE conditions and rarely delays sample release. Table~\ref{tab:minimum-experimental-reporting} summarizes the experimental information, controls and sample-handling considerations needed for reproducible interpretation.

\subsection{Beam Definition And Time Structure}
\label{sec:negative-muon-beams}

The mean incident momentum primarily determines the stopping depth, while the momentum bite (relative momentum spread)\index{momentum bite} contributes to the width of the stopping distribution. Even in a homogeneous material, the mean stopping depth depends nonlinearly on momentum, so equal momentum steps do not generally correspond to equal depth increments. A narrower bite can improve depth selectivity at the expense of beam intensity, but range straggling remains even for a monoenergetic beam. The appropriate settings therefore depend both on the material traversed and on the desired sampling depth and width (Section~\ref{sec:depth-resolved-analysis}).

Transport calculations connect these settings to the sample and upstream materials\index{Monte Carlo particle-transport}. GEANT4\index{GEANT4}~\citep{Agostinelli2003_TJH3LBC4} and PHITS\index{PHITS}~\citep{Sato2024_IAMFEVJ9} model muon transport directly, while SRIM/TRIM\index{SRIM}~\citep{Ziegler2010_RZ7TY6IU} has also been used with a mass-scaled ion surrogate~\citep{Lamotte2026_ZFD8A8R3}. The predictions depend on the assumed composition, density and geometry. When the internal structure is poorly known, momentum scans can provide additional constraints, although independent characterization may still be needed to distinguish material composition from geometrical effects.

The transverse beam profile and divergence determine how the object is illuminated. This matters particularly for small samples or localized measurements, where beam tails may also irradiate surrounding material. Measurements at the sample plane characterize the incident footprint, while subsequent scattering broadens the stopping region within the material.

The beam time structure affects both detector performance and the types of measurements that can be performed. At continuous sources\index{muon beams!continuous}, individual muons can be tagged to provide precise event-by-event timing references. Their distributed arrival times are particularly advantageous for high-resolution muonic X-ray spectroscopy, allowing higher usable counting rates in HPGe detectors before pile-up and dead-time losses\index{pile-up} become limiting~\citep{Gerchow2023_3G2RDNKJ}. Pulsed facilities\index{muon beams!pulsed} instead deliver muons in bunches with widths of order 100~ns~\citep{Hillier2019_5PFE6GSJ,Higemoto2017_BNRYVXBZ}. The accelerator pulse provides a common time reference without requiring individual muon tagging. This is particularly advantageous for decay-electron lifetime measurements, where the decay distribution can be recorded during the subsequent beam-free interval. Beam-coincident selection also suppresses uncorrelated background in prompt spectroscopy, while the intervals between pulses allow delayed activation gamma rays to be measured.

\subsection{Sample And Irradiation Geometry}
\label{sec:samples-stopping-geometry}

With the sampling region identified, positioning and mounting determine how the beam and detectors can access it without altering the object. Reproducible mounting allows locations to be revisited and limits geometrical differences between runs. The arrangement affects both muons entering the sample and photons leaving it: windows, counters and packaging change stopping and scattering, while material between the emitting region and a detector attenuates the signal\index{photon attenuation}. Shorter photon paths and unobstructed detector views are particularly valuable for low-energy lines.

When the beam footprint exceeds the region of interest, collimation restricts the irradiated area\index{collimation} at the expense of intensity. Muons intercepted by the collimator also produce radiation, making its material an important consideration. Low-$Z$ materials are generally preferable because their characteristic muonic X-rays occur at lower energies. Polyethylene\footnote{Pure polyethylene consists only of carbon and hydrogen, as (C$_2$H$_4$)$_n$. However, commonly used additives in commercial plastics can have relatively high contents of other elements, so care needs to be taken in selecting the specific material.}, for example, is well suited to measurements of elements heavier than carbon: even the highest-energy muonic-carbon transitions lie below the nitrogen $K_\alpha$ line, while their Compton continuum is confined to still lower energies. Measurements of lighter elements, particularly lithium or carbon, may instead require a different collimator material or arrangement, depending on the expected composition.

Muons stopping outside the sample, whether in upstream material or after passing through it, can contribute unwanted X-rays, capture radiation and decay-electron backgrounds. Air stops can be reduced by shortening the exposed beam path or, where sample requirements permit, using vacuum or a low-density gas such as helium. A downstream beam dump provides a controlled stopping region for muons that traverse or miss the sample. Its material follows the same spectral considerations as a collimator, while its placement must also account for attenuation of photons from the sample along paths to downstream detectors.

Consequently, the incident-muon count inferred from beam monitoring does not necessarily equal the number stopping in the sample. The stopping fraction may be difficult to determine, particularly for irregular objects, and its uncertainty can affect absolute intensity normalization and comparisons between measurements. Empirical composition calibration also requires beam measurements of reference samples with independently known compositions under comparable irradiation and detection conditions.

\subsection{Photon Detection And Rate Capability}
\label{sec:radiation-detectors}

Detector choice follows the energies of the diagnostic lines and the resolution needed to separate their contributions, including combined fitting when peaks overlap. HPGe arrays\index{high-purity germanium detectors} can combine thin-window planar detectors for low-energy lines with larger coaxial crystals for energetic X-rays and capture gamma rays~\citep{Mizuno2024_Z2PQSQTG}.

Other detector technologies address complementary requirements. Silicon drift detectors (SDDs) are useful for lower-energy X-rays, while position-sensitive CdTe detectors have enabled spectroscopic imaging with negative muons~\citep{Chiu2022_D6MSCMVX}. Cryogenic microcalorimeters based on transition-edge sensors (TESs) or metallic magnetic calorimeters (MMCs) offer substantially finer energy resolution for precision muonic-atom spectroscopy, although their active area, rate capability and cryogenic requirements impose different constraints~\citep{Saito2025_Q84FI6RN,Unger2024_39VTG8RR}.

Detector placement balances collection efficiency against spectral quality. Moving closer increases solid angle, but also the probability of recording multiple photons from the same muonic cascade in the same event. This summing\index{coincidence summing} can occur even when successive muons are well separated. At pulsed facilities, pile-up\index{pile-up} from independent muonic atoms is a major additional limitation: many muons arrive within a time interval much shorter than the pulse-processing time of HPGe detectors. Multiple photons can therefore produce distorted events and severely limit the usable counting rate per detector, motivating smaller solid angles per detector and the use of detector arrays to maintain overall collection efficiency~\citep{Tampo2024_WMLE6HV9}.

Energetic photons can also produce a Compton continuum and pair-production escape peaks, the latter commonly observed at 511 or 1022~keV below the full-energy peak, which can obscure weaker lines. Compton backgrounds can be reduced\index{Compton suppression} by surrounding Ge detectors with scintillators such as bismuth germanate (BGO), which detect escaping scattered photons and allow the corresponding Ge events to be rejected by coincidence vetoes, although genuine photopeak events accompanied by other detected radiation can also be rejected. These response features differ from lines emitted by irradiated housings or shielding, which depend on the surrounding apparatus.

\subsection{Data Acquisition And Timing}
\label{sec:timing-trigger}

The acquisition determines which information remains available for analysis. Event-level recording preserves individual hits, including detector channel, timestamp, pulse height or waveform, and associated muon-tag or accelerator timing references and veto information. Associations and timing selections can be revised offline if the required information has been retained, while information discarded during acquisition cannot be recovered.

Recorded times need calibration just as photon energies do. Delays in the detectors and electronics can make prompt signals appear at different times, and these shifts can depend on photon energy. Timing calibration\index{calibration!timing} accounts for these effects before photons are selected by their delay from the muon tag or accelerator pulse. Such selections reduce background but can also discard genuine signal, which must be accounted for in quantitative analysis. With individual muon tagging, closely spaced arrivals can make it unclear which muon produced a photon. Such ambiguities can be handled by rejecting the affected events, which reduces incorrect associations but comes at the cost of usable statistics.

Additional detectors extend the information available for analysis. Electron counters provide decay-time distributions for lifetime measurements. They can also veto decay-electron-induced background in photon spectra, complementing the rejection of ambiguous muon associations~\citep{Beyer2025_2V2NS2J2}. Incoming-muon tracking\index{muon tracking} permits spatially selected muonic X-ray spectra without narrowing the beam (Section~\ref{sec:depth-profiling-applications-limitations}). If the outgoing decay electron is also tracked and associated with the same muon, the two trajectories could constrain its three-dimensional stopping position, providing a potential route to element-resolved three-dimensional imaging.

\begin{table}[tbp]
\centering
\caption{Recommended experimental information for a reproducible negative-muon material-analysis measurement.}
\label{tab:minimum-experimental-reporting}
\footnotesize
\setlength{\tabcolsep}{3pt}
\renewcommand{\arraystretch}{1.08}
\begin{tabularx}{\linewidth}{@{}p{0.21\linewidth}X@{}}
\hline
Category & Information to report \\
\hline
Beam selection & Mean momentum at specified plane; momentum distribution, width convention and determination; optics or degrader setting; particle contamination. \\
Beam at sample & Delivered intensity or muons per pulse; profile, divergence, halo, alignment and stability; monitor definition, calibration and rate dependence; distinction between incident, tagged and stopped-muon exposures. \\
Time structure & Continuous or pulsed mode; bunch width, separation and repetition; clock synchronization, time reference and offsets; acquisition and accepted analysis intervals. \\
Irradiated geometry & Sample dimensions, assumed composition, orientation and position; upstream/downstream materials, atmosphere, holder and container; collimator aperture, material, thickness and position; beam-dump geometry and material. \\
Photon system & Detector type and active dimensions, windows/dead layers, positions and solid angles; gain and energy range; calibration-source geometry; energy and full-energy-efficiency calibrations\index{calibration!full-energy peak efficiency}, validity ranges and uncertainties; resolution convention. \\
Rate and event logic & Per-channel rates, shaping/waveform settings, thresholds and acquisition live time; pile-up rejection, summing/addback, triggers and vetoes; coincidence matching, ambiguous events, gate acceptance and recorded fields. \\
Additional detectors & When used: electron-counter geometry, thresholds and coincidence acceptance; tracker geometry, material budget, spatial resolution, alignment, timing and event association. \\
Controls and repeats & Holder/container blanks; reference identities, compositions and uncertainties; calibration range and replicates; source activities, uncertainties and reference dates; run order and remounting checks; separate pre- and post-irradiation backgrounds; background-template scaling and uncertainty. \\
Models and validation & Transport, detector and analysis software, versions and physics options; material/density inputs and incident phase space; predicted response quantities and independent validation data; access to spectra, calibration and analysis files. \\
Handling and release & Irradiation history, activation assessment, survey results, cooldown or storage, and release/return criterion. \\
\hline
\end{tabularx}
\end{table}

\section{From Events To Composition}
\label{sec:spectrum-to-composition}

Characteristic muonic X-ray energies can be used to identify elements, but recorded line intensities cannot be taken as direct measures of abundance. The intensities are also determined by where muons stop, which atoms capture them, the emitted line yields, and photon attenuation and detection. The same measured peak area can therefore correspond to different abundances under different samples and measurement conditions, making suitable reference measurements or a physical response model necessary.

\subsection{Energy Calibration And Detector Response}
\label{sec:calibration-response}

For HPGe detectors, the deposited energy is usually estimated from the height of a shaped pulse, whereas pulse integrals or time-over-threshold may be used in other detector technologies. These signals are initially expressed in electronic units and must be calibrated against lines of known energy\index{calibration!energy}, most commonly from radioactive sources. Muonic X-ray lines from reference materials\index{calibration!reference materials} such as Au, Pb and Bi can also be used, particularly at higher energies. The resulting energy scale is subject to uncertainties in the reference energies, fitted calibration-peak positions, calibration coefficients and instrumental drift. The dependence of the achievable accuracy on the energy range and readout configuration is illustrated by the wide-range HPGe system studied by Mizuno et al., in which calibration accuracies better than $0.1$~keV below $2$~MeV, and approximately $0.3$~keV at higher energies were achieved~\citep{Mizuno2024_Z2PQSQTG}.

The absolute full-energy peak efficiency\index{calibration!full-energy peak efficiency} is typically calibrated using radioactive sources of known activity and emission probabilities, placed at the sample position or in a representative measurement geometry. The measured full-energy peak count rates, divided by the corresponding photon emission rates, yield the energy-dependent efficiency. Since conventional calibration sources cover only a limited energy range, additional reference measurements may be required for higher-energy muonic X-ray lines. For example, at RIKEN, gamma rays from ${}^{27}\mathrm{Al}(p,\gamma){}^{28}\mathrm{Si}$ were used to extend the relative efficiency calibration up to $10.8$~MeV, with the absolute scale established using a $^{152}\mathrm{Eu}$ source at lower energies. The study showed that extrapolation from the low-energy calibration overestimated the measured efficiency at higher energies~\citep{Mizuno2023_UEVVJH3J}.

The finite energy resolution of a detector broadens recorded photon peaks and limits the separation of nearby lines. Its energy dependence is typically characterized by the widths of narrow calibration peaks, commonly expressed as the full width at half maximum (FWHM). Incomplete charge collection can additionally produce asymmetric tails, while natural line widths and unresolved hyperfine components further modify the observed shape of muonic X-ray peaks. Where these effects are significant, the detector response measured with narrow reference lines must be combined with the intrinsic line structure~\citep{Antognini2020_UBQH2Z3U}.

\subsection{Peak Identification And Spectral Fitting}
\label{sec:peak-identification-fitting}

\begin{figure}[tbp]
\centering
\includegraphics[width=0.9\textwidth]{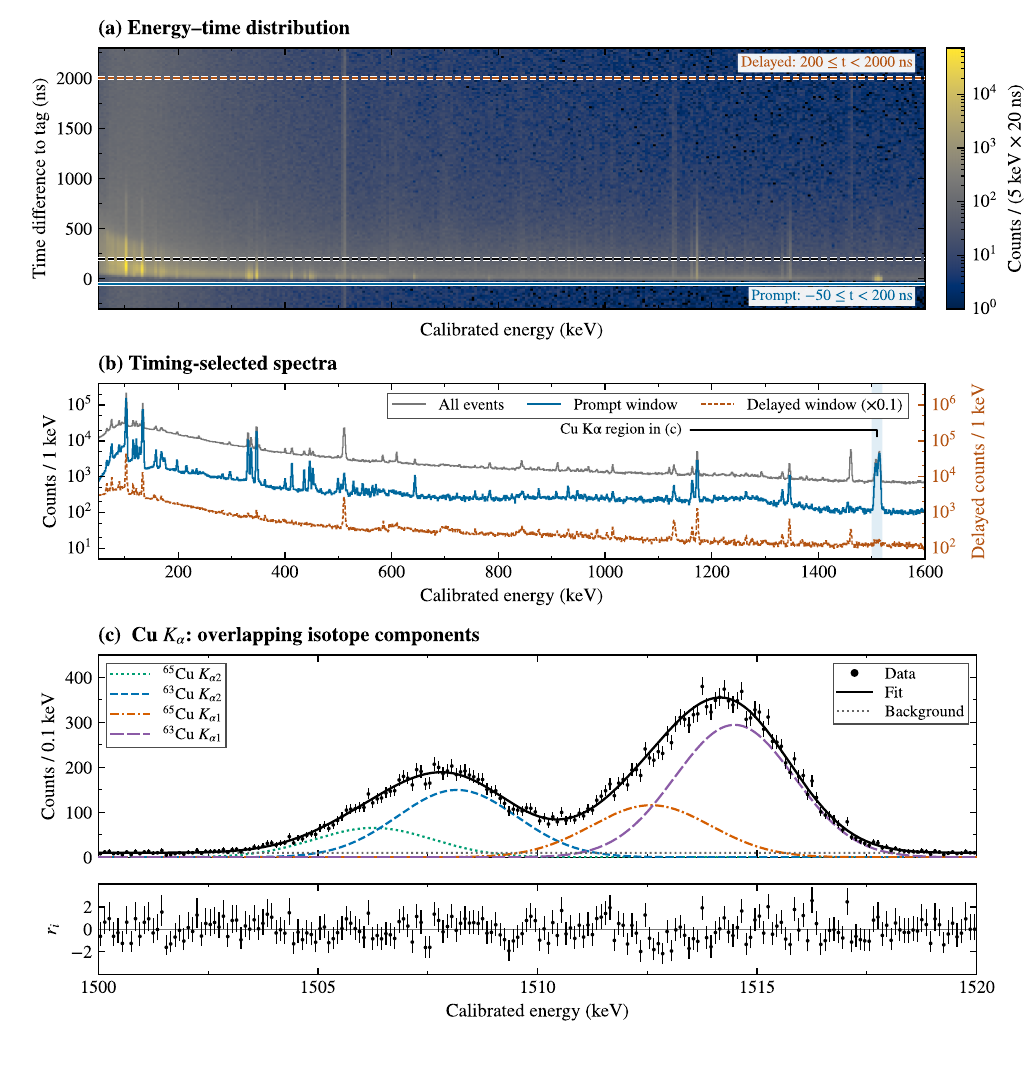}
\caption{Energy and time as complementary observables in muonic X-ray spectroscopy. (a) Prompt muonic X-rays cluster near the muon tag, while radiation following nuclear capture extends to later times. The indicated selections separate these contributions only approximately. (b) Energy spectra for all events and the two timing selections. The delayed spectrum is displayed at one tenth of its counts; its unscaled values are read on the right-hand axis. (c) The highlighted Cu \(K_\alpha\) region, shown in 0.1-keV bins compared with 1-keV bins in (b). The \(K_{\alpha1}\) and \(K_{\alpha2}\) groups are distinct, but the \(^{63}\mathrm{Cu}\) and \(^{65}\mathrm{Cu}\) contributions overlap within each group. A joint fit with constrained relative line positions estimates these components above the background. Data points with error bars are compared with the total fit. Standardized residuals \(r_i\) are shown below.
\newline
\emph{Source:} Previously unpublished experimental data acquired with the GIANT instrument at the Paul Scherrer Institute (PSI).}
\label{fig:energy-time-component-fit}

\end{figure}

Candidate muonic X-ray lines are assigned by comparing calibrated peak energies with reference transition energies. Ambiguous matches can be checked using accompanying lines from the same element. Prompt X-rays can be enhanced relative to later capture radiation by selecting events near the incoming-muon tag, as illustrated in Figure~\ref{fig:energy-time-component-fit}(a,b). Timing selection does not, however, uniquely identify the sample signal: some nuclear captures occur within the prompt window, and prompt muonic X-rays can also be produced in surrounding materials.

An identified spectral feature does not necessarily correspond to a single transition. When neighboring lines overlap, their contributions can be estimated by fitting a sum of line profiles and background components\index{spectral fitting!background components}\index{spectral fitting}. Each profile combines the calibrated detector response with the intrinsic line structure, and its integral gives the counts attributed to that component. Relative positions, widths or intensity ratios can be constrained using reference measurements or calculations when they are not determined adequately by the spectrum itself.

This distinction is illustrated by the Cu spectrum in Figure~\ref{fig:energy-time-component-fit}(c). The $K_{\alpha1}$ and $K_{\alpha2}$ groups are distinct, but the $^{63}\mathrm{Cu}$ and $^{65}\mathrm{Cu}$ contributions overlap within each group. Their areas are estimated by a joint fit, with relative line positions constrained by calculated transition energies in this case, or by published experimental reference energies in other analyses.

The statistical uncertainties of the spectral bins must be accounted for when fitting line and background components. For directly recorded counts, these follow counting statistics. If events are weighted or a separately measured background is subtracted, the bin uncertainties must also account for these operations rather than being inferred from the resulting bin contents alone.

Even when the total area of an overlapping peak group is well determined, the individual component areas can remain strongly correlated\index{spectral fitting!correlated peak areas}, as an increase in one contribution can partly compensate for a decrease in another. Their uncertainties also depend on the assumed line positions, widths and background, including uncertainties in externally constrained parameters. Residuals, as shown in Figure~\ref{fig:energy-time-component-fit}(c), help assess the agreement between model and data, while fits with alternative plausible line shapes or backgrounds test the stability of the component areas. Correlations between fitted component areas must therefore be accounted for when their sums or ratios are used to infer composition.

\subsection{Background Components}
\label{sec:background-components}

Besides the muonic X-rays of interest, spectra can contain gamma-ray lines\index{spectral fitting!background components} from nuclear capture, neutron-induced reactions and radioactive decay, as well as muonic X-rays from materials surrounding the sample. Pair-production escape peaks appear as integer multiples of the electron rest energy $m_ec^2 \approx 511\,\mathrm{keV}$ below full-energy peaks above twice this energy. In HPGe detectors, escape of characteristic Ge X-rays generated within the detector crystal can also produce peaks about $10$--$11$~keV below the full-energy peak. 

While some of these background peaks can be used as additional evidence in elemental identification (see table~\ref{tab:analytical-observables}), they are often hard to assign to the actual emitter and can mask other spectral features. Compton scattering, bremsstrahlung and charged-particle energy deposition instead contribute a broad continuum. This background increases the statistical uncertainty beneath weak peaks even when no distinct interfering line is present. In mixed samples, lower-energy lines from light elements can consequently be obscured by the Compton continuum from more energetic emission of heavier constituents.

Timing cuts suppress radiation uncorrelated with muon arrival, but not the prompt Compton continuum. The BGO anticoincidence method\index{Compton suppression} described in Section~\ref{sec:radiation-detectors} can reduce this continuum while retaining most photopeak events. For example, in Allende meteorite measurements\index{meteorites}, the reported signal-to-noise ratio (S/N) for C $K_\alpha$ increased from about $0.53$ to $1.00$, with more than $95\%$ of the peak counts retained~\citep{Mizuno2024_Z2PQSQTG}. A different selection is provided by X-ray--X-ray coincidence: a second characteristic photon from the same cascade is required in another detector. Unrelated events can thereby be rejected, but the loss of useful counts can outweigh the background reduction~\citep{Vogiatzi2023_VDCQBGQ5}.

Some background lines can also be useful. Ambient gamma-ray lines include those from $^{40}\mathrm{K}$ at $1460.8$~keV and $^{208}\mathrm{Tl}$ at $2614.5$~keV~\citep{Gilmore2008_TISPHPLB}. Monitoring their positions in ungated spectra provides a check on detector gain drift during a measurement. Beam measurements without the sample can likewise identify muonic X-rays and nuclear-capture lines originating in the holder or surrounding materials. Even if their intensities change when the sample is introduced, their known energies help distinguish these contributions from sample signals.

\subsection{Quantitative Elemental Analysis}
\label{sec:quantitative-elemental-analysis}

The expected counts in a muonic X-ray line\index{elemental analysis!quantitative response} are determined by the number of muons captured by the emitting element, its line yield\index{muonic X-rays!line yields} and the probability of recording the emitted photons. For a locally sufficiently homogeneous sample, when attenuation and detection vary little across the emitting region, the expected peak area can be written as
\begin{equation}
 \bar I_i=N_\mu^{\mathrm{stop}}F_iY_iT_i
 \varepsilon_{\mathrm{abs}}(E_i)\eta_i.
 \label{eq:elemental-line-count}
\end{equation}
Here \(N_\mu^{\mathrm{stop}}\) is the number of muons stopping in the sample, \(F_i\) the fraction captured by element \(i\), and \(Y_i\) the mean number of photons emitted in the selected line\footnote{For simplicity, one line of energy \(E_i\) is selected for each element \(i\). The relation can also be applied separately to multiple lines from the same element, using the corresponding line-specific emission yield, transmission, full-energy peak efficiency and retained fraction while keeping the same elemental capture fraction. If the line contributions are combined into an elemental intensity, their expected counts are summed.} per muon atomically captured by that element. The remaining factors describe photon transmission through the sample and intervening material (\(T_i\)), absolute full-energy peak efficiency (\(\varepsilon_{\mathrm{abs}}\)), and the fraction retained after acquisition losses and timing or event selections (\(\eta_i\)). The bar distinguishes the expected counts from the fitted, background-corrected area \(I_i\). Table~\ref{tab:composition-forward-model-terms} summarizes these quantities.

The absolute efficiency includes the source-to-detector geometry. It differs from the intrinsic full-energy peak efficiency \(\varepsilon_{\mathrm{int}}\), which is conditional on a photon reaching the detector. For isotropic emission, \(\varepsilon_{\mathrm{abs}}=(\Omega/4\pi)\varepsilon_{\mathrm{int}}\), with \(\Omega\) the detector's solid angle. Attenuation and event selection are kept separate here unless already included in the efficiency calibration.

The fraction of stopped muons captured by an element is not generally equal to its atomic fraction, because different elements have different probabilities of capturing a muon. Figure~\ref{fig:atomic-capture-muon-lifetimes}(a) illustrates how the empirical average relative capture probabilities vary with atomic number \(Z\), rather than simply scaling with \(Z\). For a homogeneous mixture with atomic fractions \(x_i\) and relative per-atom capture probabilities \(P_i\)\index{atomic capture!probabilities}, neglecting muon transfer, this fraction is
\begin{equation}
 F_i=\frac{x_iP_i}{\sum_k x_kP_k}.
 \label{eq:captured-muon-fraction}
\end{equation}
All constituents compete for capture, including those whose lines are not measured. The common normalization of the \(P_i\) cancels, while the capture fractions \(F_i\) must sum to unity.

Absolute line areas can therefore be used to infer composition when the stopped-muon count and the capture, emission and detection responses are known. In principle, they can also constrain an unobserved constituent through its effect on capture competition, provided the other constituents and their responses are sufficiently well known. In practice, however, an incident-muon monitor does not establish how many muons actually stop in the sample. Absolute line yields, photon attenuation and detection efficiency introduce further uncertainties. In layered or irregular samples, different parts of the stopping region contribute unequally to the measured signal. Transport calculations help account for these differences by estimating the muon stopping distribution and photon attenuation, as discussed in Section~\ref{sec:depth-resolved-analysis}.

\begin{table}[tbp]
\centering
\caption{Quantities in the homogeneous-sample line-count relation. One selected line is considered for each element \(i\).}
\label{tab:composition-forward-model-terms}
\footnotesize
\setlength{\tabcolsep}{4pt}
\renewcommand{\arraystretch}{1.13}
\begin{tabularx}{\linewidth}{@{}p{0.21\linewidth}X@{}}
\hline
\raggedright Quantity & \raggedright Meaning \tabularnewline
\hline
\raggedright \(N_\mu^{\mathrm{stop}}\) &
\raggedright Number of muons stopping in the sample during the analyzed exposure; this can be distinct from the number incident on the sample environment. \tabularnewline[4pt]
\raggedright \(P_i\), \(F_i\) &
\raggedright Relative per-atom capture probability and fraction of stopped muons captured by element \(i\). The scale of \(P_i\) is arbitrary; \(\sum_iF_i=1\). \tabularnewline[4pt]
\raggedright \(Y_i\) &
\raggedright Mean number of photons emitted in the selected line per muon atomically captured by element \(i\). \tabularnewline[4pt]
\raggedright \(T_i\) &
\raggedright Transmission through the sample and intervening material toward the detector. Geometrical acceptance is included in \(\varepsilon_{\mathrm{abs}}\), not in \(T_i\). \tabularnewline[4pt]
\raggedright \(\varepsilon_{\mathrm{abs}}\), \(\varepsilon_{\mathrm{int}}\) &
\raggedright Full-energy peak efficiencies per photon emitted and per photon incident on the detector, respectively. The absolute efficiency includes solid angle; external attenuation and event selection are separate here. \tabularnewline[4pt]
\raggedright \(\eta_i\) &
\raggedright Fraction of otherwise detectable full-energy events retained after acquisition losses and timing or event selections, excluding losses already corrected in the counts or calibration. \tabularnewline
\hline
\end{tabularx}
\end{table}

Taking ratios of line areas measured in the same spectrum\index{elemental analysis!intensity ratios} avoids the need to determine the number of muons stopping in the sample. The common denominator describing capture competition also cancels: for two elements, \(F_i/F_k=(x_i/x_k)(P_i/P_k)\). Combining this with the count relation gives
\begin{equation}
 \frac{\bar I_i}{\bar I_k}
 =\frac{x_i}{x_k}\frac{P_i}{P_k}
 \frac{Y_iT_i\eta_i}{Y_kT_k\eta_k}
 \frac{\varepsilon_{\mathrm{rel}}(E_i)}
 {\varepsilon_{\mathrm{rel}}(E_k)}.
 \label{eq:intensity-ratio}
\end{equation}
Here \(\varepsilon_{\mathrm{rel}}(E)\) is a relative full-energy peak efficiency curve, proportional to \(\varepsilon_{\mathrm{abs}}(E)\) for the same effective source--detector geometry but known only up to an arbitrary constant. Thus only the efficiency ratio at the two line energies is required, not the absolute or intrinsic efficiency at either energy. The atomic-abundance ratio can be obtained from the measured peak-area ratio and the remaining relative capture, yield, attenuation and event-acceptance factors, without determining the individual absolute capture fractions.

Some of the remaining factors can be constrained independently. Cascade calculations provide estimates of the line-yield ratios \(Y_i/Y_k\) (e.g. in the author-maintained preview dataset\index{muonic X-rays!preview dataset} introduced in Section~\ref{sec:muonic-x-ray-emission}). Relative photon transmission can also be estimated experimentally by comparing peak-area ratios among several transitions of each element in weakly attenuating references and the actual sample, allowing the energy dependence of attenuation to be constrained and extrapolated between characteristic-line energies.

Calculating abundance ratios from individual response corrections is possible, but generally involves substantial uncertainties even when the peak areas are measured precisely. Relative capture probabilities alone often have uncertainties of order 10\% or more~\citep{vonEgidy1982_TF95P7M2}. Furthermore, capture probabilities and cascade yields can depend on chemical environment and phase constitution (Section~\ref{sec:matrix-chemical-effects}).

A more precise approach is often possible when reference samples of independently known composition\index{calibration!reference materials} are available. Instead of determining the individual response factors, their combined effect can be measured directly using standards with comparable material properties and measurement conditions. For selected lines of elements \(i\) and \(k\), a proportional calibration is written
\begin{equation}
 \frac{I_i}{I_k}=a_{ik}\frac{x_i}{x_k},
 \label{eq:elemental-ratio-calibration}
\end{equation}
where \(a_{ik}\) is the slope determined from the reference samples. Element \(k\) provides the internal intensity reference in each spectrum, while the standards establish the calibration slope. Dividing the intensity ratio of the unknown sample by this slope gives its atomic-abundance ratio. Approximate proportionality has been demonstrated for several homogeneous metallic alloys and mixed ionic crystals~\citep{Bergmann1979_RXGJDHSB,Naumann1980_2IJN7E58}. Reference measurements spanning the expected composition establish the calibration slope and can reveal departures from this relationship. Calculated corrections, for example for attenuation, can also be combined with this method of calibration using reference materials.

The Kaiseraugst fibula\index{archaeological artifacts!Kaiseraugst fibula} study illustrates the practical choice between these approaches. Normalizing peak areas to incoming-muon counts was sensitive to sample size and collimation, while calculating abundance ratios from explicit response corrections was limited by uncertainties in capture probabilities. Ratios to Cu, calibrated using bronze and brass reference alloys, therefore provided the more reliable basis for quantification~\citep{Biswas2023_PHCJXTA7}.

Once abundance ratios to a common reference element have been determined, they can be combined and normalized to give atomic fractions. If all constituent elements are included, these fractions describe the complete elemental composition of the sampled material. Conversion to mass fractions uses \(w_i=x_iA_i/\sum_k x_kA_k\), where \(A_i\) is the mean atomic weight.

In practice, not all constituents may be included in the analysis. The resulting fractions then describe only the included elements, and even constituents individually below the detection limit\index{detection limits} can introduce significant errors if their combined abundance is appreciable. Nevertheless, a partial composition may provide all the information needed to answer the analytical question. For example, MIXE measurements of NMC111, NMC622 and NMC811 reference battery electrodes yielded Ni:Mn:Co ratios consistent with their nominal compositions~\citep{Quérel2025_L5LNYN7U}. Although lithium and oxygen are not included, these ratios characterize the relative transition-metal composition that distinguishes the cathode materials.

\subsection{Matrix And Chemical Effects}
\label{sec:matrix-chemical-effects}\index{matrix effects}

A calibration measured in one material does not necessarily transfer unchanged to another. Chemical environment\index{chemical environment} and phase constitution\index{matrix effects} can alter both capture probabilities and cascade yields~\citep{Bergmann1981_WK6KQIGW,Daniel1999_9LVENLSK}, where phase constitution means the identities and proportions of chemically or structurally distinct phases, which may coexist within a solid. Density, porosity and geometry also change stopping and photon escape. Reference samples should therefore match the relevant material and measurement geometry wherever practicable, in addition to spanning the expected composition.

Iron oxides illustrate these effects. Ninomiya et al. measured relative per-atom Fe/O capture probabilities of \(2.34\pm0.03\) in maghemite (\(\gamma\)-Fe\(_2\)O\(_3\)) and \(2.77\pm0.03\) in magnetite (Fe\(_3\)O\(_4\)), demonstrating that capture probabilities depend on more than elemental abundance~\citep{Ninomiya2020_CDGCS9I3}. In a subsequent study, the same group used these reference measurements together with differences in the relative Fe muonic X-ray intensities to determine the magnetite--maghemite composition of an ironsand sample, obtaining results consistent with M\"ossbauer spectroscopy~\citep{Ninomiya2022_L3FSK4CJ}.

Chemical effects on cascade yields have also been investigated more directly. Aramini et al. observed systematic variations in the Fe \(K_{\alpha_1}/K_{\alpha_2}\) intensity ratio among iron oxides and halides, as well as differences in B and Ca \(K_\beta/K_\alpha\) ratios between compounds. Since the overall capture fraction cancels in intensity ratios between lines of the same element, these observations provide evidence for changes in the relative X-ray yields associated with the local chemical environment~\citep{Aramini2020_TJIM6BCL}.

\subsection{Detection Limits}
\label{sec:detection-limits}

A weak fitted peak can arise from fluctuations in the background or neighboring lines. A decision threshold (critical limit) controls the false-detection probability, whereas a detection limit\index{detection limits} specifies the minimum expected signal strength giving a chosen probability of exceeding that threshold~\citep{Gilmore2008_TISPHPLB}. One possible implementation is to simulate spectra containing the background and neighboring lines but no signal from the line of interest, and fit them in the same way as the data. A threshold exceeded by about 5\% of the fitted peak areas corresponds to an estimated 5\% false-detection probability under the assumed spectral model. Repeating the procedure with progressively larger expected line areas then estimates the minimum expected area for which at least 95\% of the fitted areas exceed that threshold.

The corresponding abundance limit follows from the same calibration used for quantification. With a well-measured reference line, dividing the limiting intensity ratio by \(a_{ik}\) gives the abundance-ratio limit (Equation~\ref{eq:elemental-ratio-calibration}). Uncertainties in the background and overlapping lines enter through the spectral model, while calibration uncertainty affects the conversion to abundance.

\section{Depth-Resolved Analysis}
\label{sec:depth-resolved-analysis}

Changing the incident momentum moves the muon stopping distribution through the sample\index{depth profiling}. A sequence of spectra can therefore distinguish material near the surface from material deeper inside, and can yield information on the composition and thickness of buried layers.

\subsection{Stopping Distributions And Sampling Depth}
\label{sec:stopping-distributions-sampling-depth}

At each momentum, muons stop over a range of depths\index{stopping distributions}. Range straggling and the incident momentum spread broaden this distribution, while the materials traversed before and within the sample determine its position and shape. In layered samples, changes in density and stopping power at material interfaces\index{depth profiling!layer interfaces} can cause abrupt changes in stopping probability, producing strongly non-Gaussian profiles~\citep{Lamotte2026_ZFD8A8R3}.

\begin{figure}[tbp]
\centering
\includegraphics[width=0.85\textwidth]{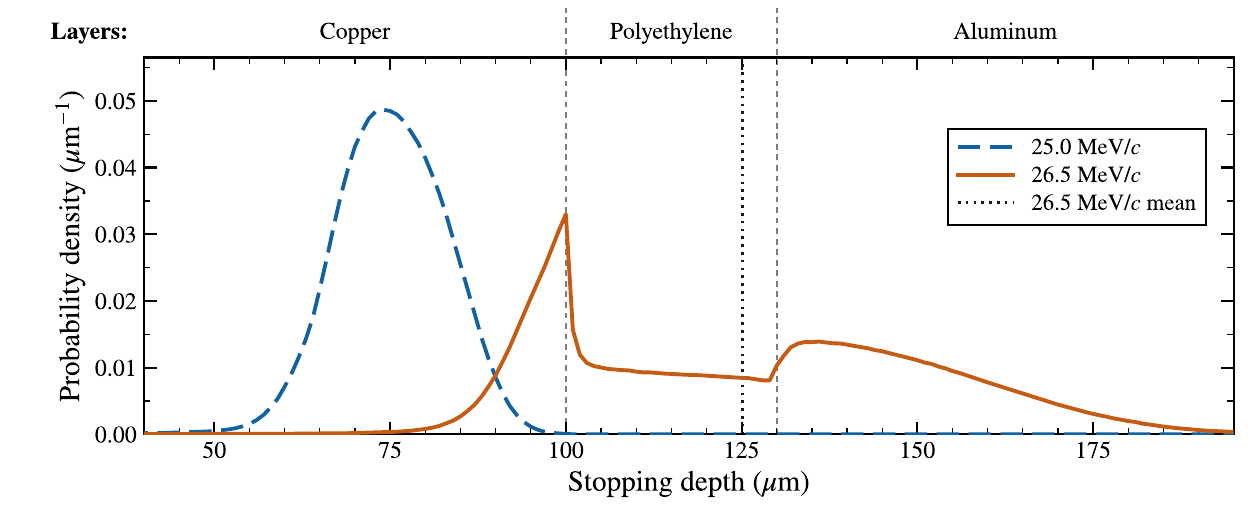}
\caption{Illustrative GEANT4 negative-muon stopping-depth distributions for a hypothetical copper/polyethylene/aluminum target, with layer thicknesses of 100, 30 and 100~\(\mu\mathrm{m}\), respectively. Incident momenta are 25.0 and 26.5~MeV/\(c\). Each curve represents the probability density per unit geometrical depth, separately normalized over muons stopping within the target. At the lower momentum almost all stops occur in Cu, while at the higher momentum the distribution spans both interfaces, where contrasts in density and stopping power cause abrupt changes in its shape. At 26.5~MeV/\(c\), the mean stopping depth, marked by a dotted line, lies within polyethylene even though most stopped muons are in the adjacent Cu and Al layers.}\index{stopping distributions}
\label{fig:stopping-depth-layer-interfaces}\index{GEANT4}

\end{figure}

Figure~\ref{fig:stopping-depth-layer-interfaces} contrasts a relatively smooth stopping profile within one layer with a distribution spanning two interfaces. The mean stopping depth alone may then give a misleading impression of the sampled region. The median or most probable depth can offer complementary descriptions, but interpreting the scan requires the full distribution, including its width, shape and contributions from individual layers.

The contribution of a layer to the measured spectrum depends on the number of muons stopping there, the capture probabilities and line yields of its constituents, and the probability that the emitted photons escape and are detected. For example, attenuation can suppress the detected signal from a buried layer even when many muons reach it. The stopping distribution and the depth distribution of the detected signal are therefore related, but do not necessarily have the same shape.

\subsection{Momentum Scans And Layer Interpretation}
\label{sec:momentum-scans-layer-interpretation}

In a momentum scan, spectra are recorded at successive incident momenta\index{depth profiling!momentum scans} and the areas of selected muonic X-ray lines are fitted. Transport calculations for the beam, upstream materials and a proposed sample composition and geometry give the stopping distribution at each setting. The signal response introduced in Section~\ref{sec:quantitative-elemental-analysis} then gives the expected line areas for comparison with the measurements. Even a broad stopping distribution produces a characteristic change in the relative signals from adjacent layers as it moves across their interface, allowing the boundary to be located more precisely than the distribution's width when the response is well characterized.

\begin{figure}[tbp]
\centering
\includegraphics[width=\textwidth]{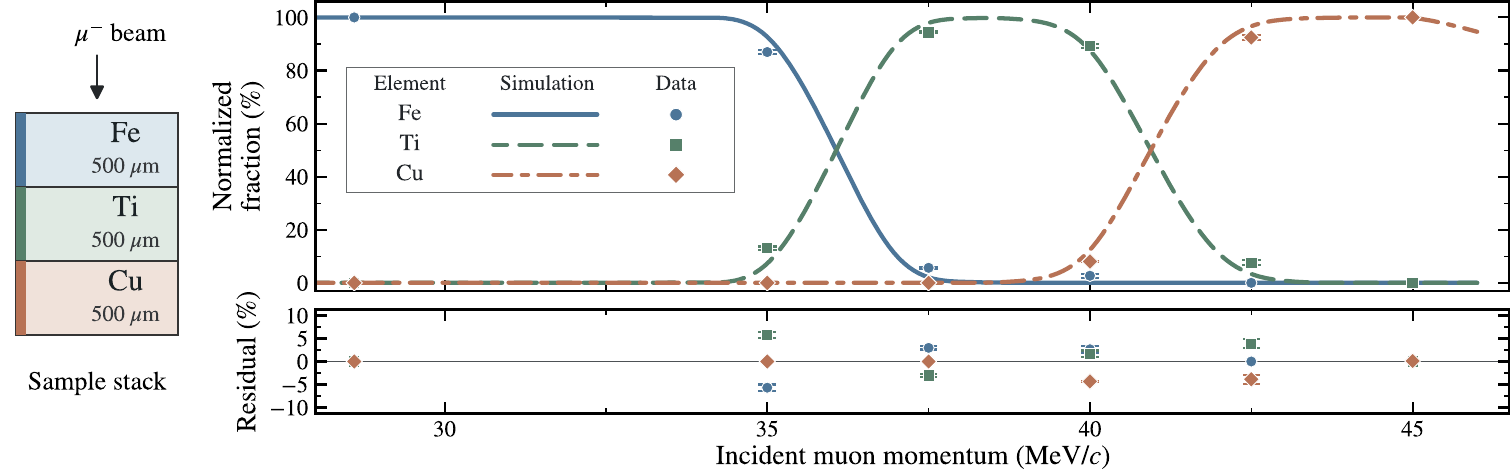}
\caption{Momentum-dependent contributions from a known three-layer Fe/Ti/Cu target. The schematic shows the negative-muon beam entering the Fe layer, followed by Ti and Cu, each 500~\(\mu\mathrm{m}\) thick. In the upper panel, lines give the PHITS-calculated fractions of muons stopping in each layer, while symbols show the measured muonic \(K_\alpha\) intensity fractions, obtained from background-subtracted peak areas corrected for detector efficiency and normalized to their sum over Fe, Ti and Cu at each momentum. The lower panel shows the residuals (measured minus simulated fractions, in percentage points).\newline
\emph{Source:} Adapted from Fig.~3 of Biswas et al.~\citep{Biswas2022_TV3XBB3G}. \textcopyright{} 2022 the authors, \href{https://creativecommons.org/licenses/by/4.0/}{CC BY 4.0}.}\index{depth profiling!momentum scans}
\label{fig:fe-ti-cu-layer-fractions}\index{PHITS}

\end{figure}

Figure~\ref{fig:fe-ti-cu-layer-fractions} shows a simple comparison for a known stack of Fe/Ti/Cu plates. Selected \(K_\alpha\) peak areas were corrected for detector efficiency and normalized to their sum over Fe, Ti and Cu at each momentum. Even after efficiency correction, the relative intensities depend on the line yields and on attenuation in the sample. The measured fractions broadly tracked the PHITS-calculated stopping fractions for the three layers, with residuals within about 10 percentage points. Each element occurs in only one layer, so the changing signals trace different parts of the stack.

In many objects, the layer geometry and composition are only partly known. An element may also occur in several layers, so identifying it from its line energy does not establish which layer produced the signal. Analysis then starts with the available dimensions and material information, and tests how changes in uncertain layer properties affect agreement with the measured scan.

Gilded standards studied at ISIS illustrate this procedure. For a rough amalgam-gilded sample, adjusting the assumed Au thickness improved the agreement between simulations and the measured momentum scan, but a substantial mismatch remained. Lowering the effective density to represent cracks and voids improved the agreement further~\citep{Cataldo2025_7AYKDC2C}. Interpreting such a scan may therefore require several iterations of adjusting the sample model, recalculating the expected signals and comparing them with the measurements.

\subsection{Spatial Imaging And Elemental Tomography}
\label{sec:depth-profiling-applications-limitations}\index{elemental tomography}

Momentum scans provide depth-dependent information, but interpreting them in complex objects also depends on knowing their internal structure. A conventional scan averages signals over the irradiated area, so different arrangements of material can produce similar responses. For example, a coating that varies in thickness across that area can resemble a gradual change in composition with depth.

Complementary X-ray tomography or neutron imaging can provide the geometry for a three-dimensional transport model, as demonstrated for neutron prompt-gamma activation analysis~\citep{Szentmiklósi2021_IQERXUHI}. In muon analysis, such a model can serve as a digital twin, with compositions and densities assigned from independent measurements or estimates.

Spatial information can also come from the muon measurement itself. A collimator restricts irradiation to a chosen spot, but intercepts muons that could probe other parts of the sample and produces radiation that can obscure sample signals (Section~\ref{sec:samples-stopping-geometry}). Mapping several spots then requires separate acquisitions after moving the sample or collimator. Incoming-muon tracking\index{muon tracking} instead allows the spatial selection to be made during analysis.

A tracking detector measures muon trajectories before they enter the sample. Associating these tracks with detected X-rays allows spectra to be selected by their projected positions at the sample, as demonstrated for different regions of a multi-material plate at PSI~\citep{Zhao2025_W7JG4RQS}. This offline collimation allows several regions to be examined from the same acquisition, with the selections changed afterwards. Tracks projected outside the sample can also be rejected to reduce contributions from surrounding material.

Mapping the intensities of selected characteristic lines gives element-sensitive images. Combining these maps over a momentum scan provides a route to elemental tomography\index{elemental tomography}, using the calculated stopping distributions to relate each map to depth. Signals from the irradiated regions are acquired together, rather than through a separate momentum scan at every lateral position.

A further development would be to track the outgoing decay electron as well. For muons that decay, fitting a common vertex to the incoming muon and outgoing electron tracks could estimate the stopping position in three dimensions, accounting for scattering and tracking uncertainties. Associating this vertex with the muonic X-rays would provide event-by-event spatial information, reducing reliance on simulated stopping depths and independent measurements of internal geometry for locating the emitting region.

An alternative approach obtains spatial information from the emitted photons rather than the incoming muons. Pinhole cameras form projections of the muonic X-ray emission\index{muonic X-ray imaging}, which can be combined from different viewing angles to reconstruct its three-dimensional distribution. At J-PARC, for example, this approach was used to reconstruct silicon and oxygen emission from the ceramic body of a historical crucible~\citep{Chiu2025_M5L4TH2K}. The signal-response treatment in Section~\ref{sec:quantitative-elemental-analysis} connects spatially resolved line intensities to local elemental composition.

\section{Isotopic And Capture-Based Analysis}
\label{sec:isotopic-analysis}

The preceding sections have focused on elemental composition from muonic X-ray spectra and depth information from momentum scans. Isotope ratios\index{isotope analysis} address other questions, from reconstructing past diets and mobility to tracing the geological origins of materials. Such measurements typically rely on mass spectrometry of sampled material\index{mass spectrometry}, which may not be acceptable for irreplaceable objects. Isotope-dependent structure in muonic X-ray spectra offers a potential way to access isotope information without removing material.

Nuclear capture and muon disappearance offer further ways to identify and quantify constituents. The gamma rays of capture products and the time distributions of decay electrons can support elemental analysis as well as isotope measurements, including cases where the corresponding muonic X-rays are difficult to observe.

\subsection{Isotope Shifts In Muonic X-Rays}
\label{sec:isotope-shifts}\index{isotope shifts}

Isotopes have different masses and nuclear charge distributions, so their muonic energy levels differ. The resulting isotope shift of a transition\index{isotope shifts} reflects the changes in both levels. Reduced-mass and recoil effects contribute alongside the finite size and structure of the nucleus (Section~\ref{sec:muonic-x-ray-emission}).

An isotope shift can be measured even when it is smaller than the instrumental line width. For example, measurements of enriched chlorine targets with the GIANT HPGe array at PSI gave a \(2p\rightarrow1s\) shift of \(E(^{37}\mathrm{Cl})-E(^{35}\mathrm{Cl})=-0.144\pm0.012\)~keV~\citep{Beyer2026_QAZYKQMW}, well below the energy resolution of the detectors used. The enriched targets allowed the peak positions to be determined separately. In a mixture, the isotope shifts and relative line intensities can in principle be fitted simultaneously, but overlapping components can make these parameters strongly correlated. In compositional analysis, however, the isotope shifts are usually taken from previous measurements or calculations and used to constrain the fit, rather than actually measured.

With the isotope shifts constrained, fitting the overlapping peaks yields the individual isotope-component areas. Their conversion to isotope fractions follows the same approach as for elemental analysis (Section~\ref{sec:quantitative-elemental-analysis}), but the close photon energies mean that differences in detector efficiency and attenuation largely cancel. Differences in muonic-atom formation and cascade yields may still matter.

Measurements on metallic lead and galena\index{lead!isotope ratios} have demonstrated isotope-ratio analysis from overlapping muonic X-ray peaks, with relative uncertainties of roughly 10\% for the major isotope ratios~\citep{Ninomiya2019_68TD2EMN,Terada2024_DBGZPSIX}. The results were broadly consistent with mass spectrometry, but the weak \(^{204}\)Pb contribution in galena showed a substantial discrepancy. Both analyses assumed equal isotope sensitivity, so differences in muonic-atom formation or cascade yields could have affected the inferred ratios.

\begin{figure}[tbp]
\centering
\includegraphics[width=0.9\textwidth]{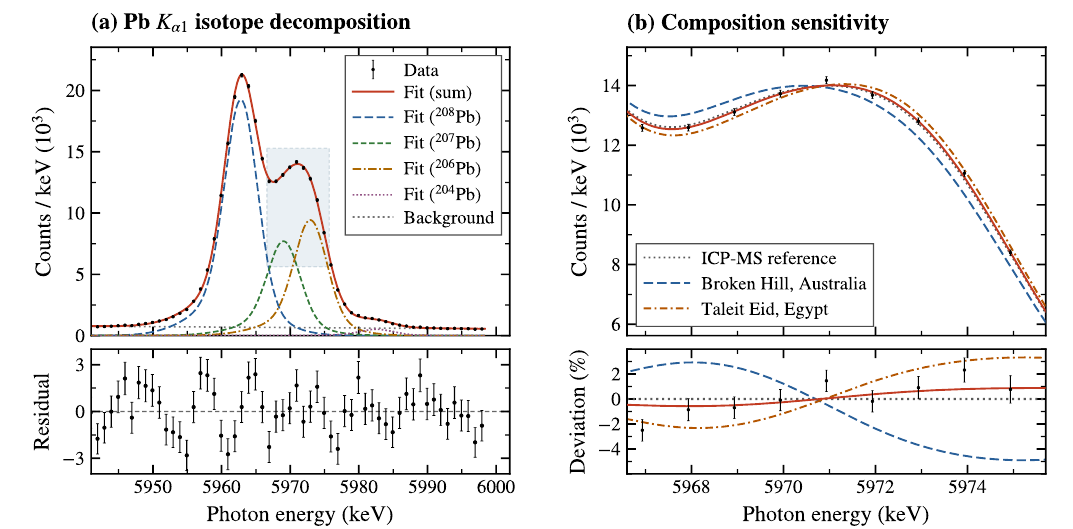}
\caption{Measured muonic Pb \(K_{\alpha1}\) full-energy spectrum of a cast, tube-like Roman lead fragment excavated at Augusta Raurica (Augst/CH, inventory no.~AR 1972.6776) and its isotope-component fit. (a) Data and the fitted sum of overlapping \(^{208}\)Pb, \(^{207}\)Pb, \(^{206}\)Pb and \(^{204}\)Pb contributions, with background and standardized residuals. The shaded rectangle marks the region enlarged in (b). (b) The measured data and fit are compared with a reference spectrum predicted from the sample's composition independently determined by inductively coupled plasma mass spectrometry (ICP-MS)~\citep{GuenetteBeckFurger2004} and spectra for two illustrative natural-ore compositions: Broken Hill (Australia)~\citep{Godwin1988_LEADTABLE} and Taleit Eid (Egypt)~\citep{Westner2021_GlobaLID}. The lower strip shows percentage deviations from the reference spectrum.\newline
\emph{Source:} Previously unpublished experimental data acquired with the GIANT instrument at the Paul Scherrer Institute (PSI). The measured spectrum and current fit are presented as an illustrative single-detector example. A comprehensive analysis of the full dataset will be published separately.}\index{archaeological artifacts!Roman lead fragment}\index{Roman lead fragment|see{archaeological artifacts, Roman lead fragment}}\index{lead!isotope ratios}
\label{fig:pb-isotope-fit-sensitivity}

\end{figure}

Figure~\ref{fig:pb-isotope-fit-sensitivity} shows a measured Pb \(K_{\alpha1}\) spectrum with its fitted isotope components. Predictions for two illustrative ore compositions differ by a few percent from the prediction based on the sample's independently measured isotope composition, most noticeably on the higher-energy shoulder. 

Lead isotope ratios are widely used to investigate the provenance of archaeological metals~\citep{Penanes2022_HZ35AZP9}. Such studies typically require relative accuracies of a few per mille or better, substantially beyond what has so far been demonstrated with muonic X-rays or other non-destructive isotope-sensitive methods, including neutron resonance transmission analysis (NRTA)\index{neutron resonance transmission analysis}\index{NRTA|see{neutron resonance transmission analysis}} and nuclear resonance fluorescence (NRF)\index{nuclear resonance fluorescence}\index{NRF|see{nuclear resonance fluorescence}}~\citep{Noguere2007_NRTAPb,Ohgaki2024_UVSORPb}. Reaching this level, including control of isotope-dependent response, could provide the first non-destructive approach capable of lead-isotope provenance analysis.

\subsection{Capture Gamma Rays And Radioactive Products}
\label{sec:isotope-specific-gamma-rays}

The energies of gamma rays following nuclear capture identify transitions in the capture products or their subsequent decay products. Nuclear capture initially reduces the nuclear charge by one, while subsequent emission of neutrons, protons or alpha particles can produce other residual nuclei (Section~\ref{sec:decay-nuclear-capture}). Different parent elements or isotopes can therefore contribute to the same observed gamma-ray line.

The calibration approach developed for muonic X-rays in Section~\ref{sec:quantitative-elemental-analysis} also applies, with the response accounting for all contributing parent nuclides. The line yield per atomically captured muon now includes the nuclear-capture probability and the subsequent production and gamma-emission branches. These requirements are shared by prompt gamma rays emitted as capture products de-excite and gamma rays emitted later through radioactive decay.

Prompt gamma rays\index{nuclear capture!prompt gamma rays} from Pt and Pd nuclei produced by capture on Au and Ag can be used to determine the original alloy composition. Their intensity ratio, calibrated against known alloys, was used to analyze an Au--Ag coin~\citep{Ninomiya2016_S73LDBKS}.

Prompt capture gamma rays\index{nuclear capture!prompt gamma rays} can also provide isotope-sensitive signals. For example, the 351-keV gamma ray from \(^{207}\)Tl was substantially stronger in an enriched \(^{208}\)Pb sample than in natural Pb, reflecting their different isotope compositions. However, the same line can originate either from capture on \(^{208}\)Pb followed by neutron emission or from capture on \(^{207}\)Pb without neutron emission. Quantitative isotope analysis therefore requires the relative yields of these channels to be known or calibrated~\citep{Ninomiya2018_5MUIWUJ9}.

Radioactive capture products provide an additional time-dependent signature\index{nuclear capture!activation gamma rays}: their decay gamma rays can be identified by both energy and half-life and, for sufficiently long-lived products, measured after irradiation. Unlike prompt gamma rays, their intensities reflect the population of radioactive nuclei accumulated during irradiation and depleted by decay. Quantitative analysis must therefore account for the timing of irradiation and counting.

Decay gamma rays can provide a complementary signal for minor constituents that are difficult to identify from their muonic X-rays alone. In the cast-iron reference series studied by Inagaki et al., the 1779-keV decay gamma ray from \(^{28}\)Al, produced by muon capture on \(^{28}\)Si, was detected in the sample containing 0.36 weight percent (wt\%) Si, whereas the corresponding muonic Si X-rays were not detected even in a sample containing 1.36 wt\% Si~\citep{Inagaki2026_SIRUN3Z9}.

Radioactive capture products can also provide isotope-sensitive signals with a less ambiguous parent assignment. Unlike the prompt \(^{207}\)Tl line discussed above, \(^{208}\)Tl can only originate from \(^{208}\)Pb among the stable Pb isotopes, because muon capture reduces the nuclear charge without increasing the mass number and \(^{208}\)Pb is the heaviest of these isotopes. The 2614-keV line following \(^{208}\)Tl decay was therefore used to estimate the \(^{208}\)Pb abundance, although substantial natural background and limited detection efficiency resulted in a less precise measurement~\citep{Kudo2019_8FZIW55X}.

\subsection{Analysis From Muon Lifetimes}
\label{sec:isotope-capture-lifetime}

The lifetimes of the muonic atoms themselves provide another way to distinguish constituents\index{muon disappearance lifetimes!composition analysis}. Nuclear capture competes with decay in orbit, so the decay-electron signal decreases with the total muon disappearance rate\index{decay-electron timing} (Section~\ref{sec:decay-nuclear-capture}). This rate depends on the element and isotope in which the muon is bound. A mixture can therefore contain several lifetime components, which can be separated when their time constants differ sufficiently.

For independently disappearing ground-state populations \(M_a\) present at \(t=0\), the electron emission rate is
\begin{equation}
 r_e(t)=\sum_a M_a\lambda_{\mathrm{DIO},a}
 \exp(-t/\tau_a),
 \label{eq:isotope-electron-time-response}
\end{equation}
where \(\lambda_{\mathrm{DIO},a}\) and \(\tau_a\) are the decay-in-orbit rate and disappearance lifetime of population \(a\).

Experimentally measured disappearance lifetimes are available for many elements and a smaller number of isotopes (Figure~\ref{fig:atomic-capture-muon-lifetimes}(b)). Where available, these values can be fixed when fitting the decay-electron time distribution. The fitted amplitudes then give the relative muonic-atom populations after accounting for decay-in-orbit rates and the electron-detection response. Converting these populations to elemental or isotope abundances additionally requires the relative atomic-capture probabilities (Section~\ref{sec:quantitative-elemental-analysis}), which can be estimated or calibrated using reference samples. The beam-pulse shape and timing response must also be included in the fit.

Carbon in steel\index{carbon!in steel} illustrates the benefit of a large lifetime contrast. Muons bound to carbon have a disappearance lifetime of approximately 2.0~\(\mu\)s, compared with 0.2~\(\mu\)s for iron. The carbon decay-electron signal therefore persists after the iron contribution has largely disappeared, allowing carbon to be detected at the per-mille level in steel, where its muonic X-rays are difficult to distinguish from the Compton background~\citep{Ninomiya2024_IAKMFPE5}.

Isotope analysis from decay-electron timing is more challenging\index{decay-electron timing} because the lifetime differences are generally smaller. For example, the measured disappearance lifetimes of \(^{28}\)Si, \(^{29}\)Si and \(^{30}\)Si are approximately 0.744, 0.794 and 0.859~\(\mu\)s, respectively~\citep{Mizuno2025_V3JQGWVK}. Unlike the well-separated carbon and iron components, these closely spaced exponentials overlap strongly. As with overlapping muonic X-ray peaks, their fitted amplitudes can compensate for one another, making the individual isotope abundances difficult to determine.

\section{Representative Applications}
\label{sec:representative-applications}

Negative-muon material analysis has been applied to a wide range of problems, with many noteworthy studies beyond those discussed here. The following examples were selected to illustrate different uses of the method rather than provide a comprehensive survey.

\subsection{Cultural Heritage And Archaeology}
\label{sec:applications-cultural-heritage}

Many cultural heritage objects\index{cultural heritage} are unique and irreplaceable, so destructive sampling is often ruled out altogether. Moreover, corrosion and conservation treatments can make surface measurements unrepresentative of the underlying material, as the following examples illustrate.

Before iron smelting became widespread, meteoritic iron\index{meteoritic iron!archaeological provenance} was an extremely rare and highly prized raw material used to make tools and ornaments. The Twannberg iron-meteorite strewn field near Lake Biel in Switzerland prompted a search for such objects in local archaeological collections. Portable X-ray fluorescence (XRF)\index{X-ray fluorescence}\index{XRF|see{X-ray fluorescence}} identified an iron arrowhead\index{archaeological artifacts!Morigen arrowhead@Mörigen arrowhead} with a high Ni content from the Late Bronze Age pile-dwelling settlement at Mörigen (900--800 BCE), only a few kilometers from the strewn field. Mineralogical analysis and the detection of cosmogenic \(^{26}\)Al by gamma spectrometry confirmed its meteoritic origin.

The question was whether the metal came from Twannberg. XRF measurements varied across the partially oxidized surface, so MIXE measurements at PSI compared the underlying metal with fresh and oxidized Twannberg samples. In the oxidized reference, the inferred Ni content increased with sampling depth towards the value for fresh metal. In the arrowhead, it remained near 8.3~wt\% throughout the momentum scan, compared with 4.6~wt\% in fresh Twannberg material, with both mass fractions normalized over Fe, Ni and Co. The difference persisted beneath the corrosion and excluded Twannberg as the source.

Combined with Ge concentrations from XRF, the Ni result favored the IAB iron-meteorite complex. The authors proposed Kaalijarv in Estonia as the most likely source: its Bronze Age impact had produced many small fragments that could have been collected and worked. Such an origin would imply transport over roughly 1,600~km, suggesting long-distance exchange between the Baltic region and central Europe~\citep{Hofmann2023_CSXMHZ5J}.

Composition can also reveal how an object was made. A late-antique knob-bow fibula (a type of brooch)\index{archaeological artifacts!Kaiseraugst fibula}, excavated in 2018 at Augusta Raurica (Kaiseraugst/CH), combined an ornamental body with a spiral spring and needle. Its form and working marks suggested that the knob, bow and foot had been cast as one piece, while the spring and needle were worked separately. Because the object was rare and well preserved, destructive sampling was excluded. Its patinated surface had also received an acrylic conservation coating, making surface XRF unsuitable for determining the underlying alloy composition.

At PSI, six positions on the knob, bow, foot and spiral were irradiated for approximately 1.5~h each with a collimated 33~MeV/$c$ negative-muon beam. The nominal stopping depth was about 0.32~mm in copper, allowing measurements beneath the patina. Muonic X-ray peak-area ratios relative to Cu were calibrated using five brass and bronze certified reference materials. The knob, bow and foot had similar compositions, with an average Pb content of about 12~wt\%, compared with only 3~wt\% in the spiral. These mass fractions were normalized over Cu, Zn, Sn and Pb. An Fe signal at the spiral was attributed to corrosion from its iron axis pin rather than to the bronze alloy.

The Pb-rich body alloy favored the flow of molten metal during casting, while the lower Pb content of the spiral was consistent with the strength and ductility needed for a worked spring and needle. Together with the object's shape and working marks, the compositional differences corroborated its two-workpiece construction and indicated deliberate selection of alloys for distinct functions~\citep{Biswas2023_PHCJXTA7}.

The surface may also have been deliberately modified. That possibility mattered when assessing Roman gold coins, or aurei\index{archaeological artifacts!Roman gold coins}\index{Roman gold coins|see{archaeological artifacts, Roman gold coins}}, struck during the civil wars of 68--69~CE, a period of political upheaval and financial strain. XRF measurements of 44 coins spanning the years before, during and after the conflict suggested that some had been issued with unusually low gold purity. But XRF primarily probes the surface, which need not reflect the alloy beneath. Establishing whether these coins were genuinely debased required a measurement of their interiors, without removing material from the valuable objects.

At the RIKEN--RAL muon facility at ISIS, twelve of the coins were therefore examined using muonic X-rays. Au, Ag and Cu signals were evaluated against reference metals and alloys, with the muons stopping approximately 0.4~mm inside the roughly 1-mm-thick coins. The resulting subsurface compositions agreed with the XRF results: the low gold contents were not an artifact of surface enrichment or alteration.

Some coins\index{archaeological artifacts!Roman gold coins} struck during the civil wars contained only about 84--94~wt\% Au, with additions of both Ag and Cu. Slightly reduced gold purity persisted during the early years of Vespasian's reign before more consistent high-purity coinage returned. The authors interpreted these findings as metallurgical evidence of sustained disruption to Roman minting. They also placed the use of copper to debase imperial gold coinage roughly 185 years earlier than previously demonstrated~\citep{Green2022_W8J9FQZP}.

\subsection{Layered, Sealed, And Energy-Storage Systems}
\label{sec:applications-energy-materials}

Negative-muon analysis can reveal the composition of materials that cannot be accessed directly, whether sealed inside containers\index{sealed containers} or buried beneath other layers. One such case involved a glass medicine bottle that belonged to Ogata Koan (1810–1863), a prominent Japanese physician. Its stopper had become stuck, so it could no longer be opened without damaging it. It contained a white powder and bore a single Japanese character shared by the historical names for calomel and licorice root. Pharmaceutical records and the powder's appearance already suggested calomel, but its identity could not be confirmed by surface analysis.

To establish the method, the researchers at J-PARC first measured a sealed preparation containing mercuric chloride, HgCl\(_2\). When examining the historical bottle, the negative-muon momentum was varied to distinguish muonic X-rays originating in the glass (Pb, Si and O) from those in the powder (Hg and Cl). The Hg-to-Cl muonic X-ray intensity ratio was markedly higher than in the mercuric-chloride reference. Together with the historical evidence, this supported identification of the powder as calomel, mercurous chloride (Hg\(_2\)Cl\(_2\)), without disturbing the sealed bottle~\citep{Shimada-Takaura2021_4PUHUPY4}.

Batteries\index{batteries} present a more complex sealed-container problem: multiple active layers are buried behind a pouch that conventional X-ray methods struggle to probe. Opening the cell can alter air-sensitive components, while thinning it for analysis may change its behavior. The challenge is therefore to identify both the elements and the layers from which their signals originate.

At PSI, this was tested in a working, 0.7-mm-thick NMC811/graphite pouch cell. As muon momentum increased, the signals from cathode Ni, Mn and Co, separator Si, and anode current-collector Cu changed in accord with modeled stopping distributions. Because each distribution spans a finite depth, the model was essential for assigning signals to layers. The inferred cathode Ni:Mn:Co ratio stayed close to 8:1:1 throughout the sampled depths, demonstrating that the relative electrode composition could be recovered without opening the cell.

One important limitation emerged from the same study. A metallic lithium foil inside a sealed pouch produced clear muonic X-rays, but lithium could not be identified unambiguously in a separate lithiated NMC622 electrode. Competing muon capture by the transition metals reduced its emission, and a nearby carbon line complicated identification of Li \(K_\alpha\). Sufficient penetration, therefore, does not guarantee elemental sensitivity: the spectrum depends on which atoms capture muons and on which emitted lines can be resolved~\citep{Quérel2025_L5LNYN7U}.

That distinction becomes useful when investigating battery degradation. During rapid charging, lithium may deposit as metal on the graphite anode\index{batteries!lithium deposition} rather than entering it, reducing capacity and raising safety concerns. Since a charged anode already contains lithium, the challenge is to identify the unwanted metallic deposits. Their comparatively strong muonic X-ray response offers a way to distinguish them.

At J-PARC, a reference pouch cell was compared with two subjected to repeated high-rate charging. The cycled cells showed an excess Li-sensitive signal near the anode surface. Because the Li line overlaps carbon emission, the analysis used another carbon line for normalization and corrected for attenuation. Subsequent \(^{7}\)Li nuclear magnetic resonance (NMR) measurements and chemical assays established metallic lithium deposits of about 15 and 46~\(\mu\)g/cm\(^{2}\) in the aged cells. The corrected muonic response increased with the independently measured amounts, providing a calibration for quantifying lithium deposition in intact cells under these conditions~\citep{Umegaki2025_A45634XA}.

\subsection{Planetary Materials}
\label{sec:applications-geological-materials}

Preserving the sample presents a different challenge when material is scarce rather than sealed. The grains returned from asteroid Ryugu\index{Ryugu (asteroid)} are heterogeneous and irreplaceable: analyzing too little may misrepresent their overall composition, while destructive methods consume material needed for other studies.

At J-PARC, ten intact grains totaling about 0.12~g were examined together. Muonic X-rays measured C, N and O alongside heavier elements without consuming the grains. Ryugu's composition broadly resembled that of carbon-rich meteorites\index{meteorites}, but its oxygen abundance relative to silicon was about 25\% lower than in a reference meteorite. The difference may reflect alteration of the reference meteorite on Earth. Thus, while meteorites helped establish Ryugu's composition, Ryugu itself provided a way to question how faithfully they preserve their original composition~\citep{Ninomiya2024_SXIJ5KNN}.

\section{Summary And Method Selection}
\label{sec:summary}

Negative muons provide elemental and selected isotope information from material that would otherwise be difficult, or even impossible, to sample. Their incident momentum controls where they tend to stop, and the energetic radiation they produce can escape from beneath altered surfaces or through surrounding material. This combination allows composition to be examined inside intact objects, with measurements at several momenta testing how it changes with depth.

Each measured spectrum combines contributions from a finite region, weighted by capture, emission and detection. A change in intensity can therefore reflect a change in composition, a change in the material sampled, or both. Transport calculations describe stopping and photon escape, while measurements of reference materials establish how the signals vary with known composition. Uncertainties in the measured signals and in the calibrated or modeled response both contribute to the uncertainty in the inferred composition.

Muonic X-rays are often the starting point, but capture-product gamma rays or decay-electron time distributions can distinguish constituents that are difficult to detect in the X-ray spectrum. The choice of signal therefore depends on the contrast available in the particular material. For isotope analysis, the useful precision likewise depends on how well the component responses can be distinguished and calibrated. A partial composition or a ratio between selected constituents may already answer the material question, without requiring every constituent to be quantified.

Other measurements may answer the material question directly or support the interpretation of muon data (Table~\ref{tab:method-comparison}). If the accessible surface is representative of the material of interest, methods such as XRF\index{X-ray fluorescence} may already provide sufficient elemental information. If subsurface composition is the concern, surface measurements can instead provide a reference for comparison with a muon depth profile. Where internal geometry is uncertain, imaging methods such as X-ray tomography or neutron imaging can help constrain transport calculations, provided the relevant structures can be resolved.

\begin{table}[tbp]
\centering
\caption{Complementary strengths and practical constraints of selected methods for elemental and isotope analysis. Performance depends on the instrument, material and required information.}
\label{tab:method-comparison}
\footnotesize
\setlength{\tabcolsep}{4pt}
\renewcommand{\arraystretch}{1.18}
\begin{tabularx}{\linewidth}{@{}p{0.16\linewidth}p{0.35\linewidth}X@{}}
\hline
\raggedright Method family & \raggedright Particular strengths and uses & \raggedright Principal selection constraints \tabularnewline
\hline
\raggedright XRF & \raggedright Rapid elemental screening and mapping, including on-site analysis with portable instruments. & \raggedright Surface alteration, photon attenuation and geometry determine which material contributes to the spectrum. \tabularnewline
\raggedright Ion-beam methods & \raggedright Elemental analysis and microbeam mapping by particle-induced X-ray emission (PIXE)\index{particle-induced X-ray emission}\index{PIXE|see{particle-induced X-ray emission}}. Related scattering and nuclear-reaction methods can add depth or selected isotope information. & \raggedright Ion range and surface condition constrain the analyzed region. For PIXE, the emitted X-rays must also escape the sample. \tabularnewline
\raggedright Neutron methods & \raggedright Elemental analysis of bulk or concealed material through prompt-gamma or activation measurements. Selected isotope measurements by neutron resonance transmission\index{neutron resonance transmission analysis}. & \raggedright Sensitivity depends strongly on nuclide and interaction. Depth selectivity is generally limited. Geometry and attenuation affect interpretation. Facility access and possible activation constrain use. \tabularnewline
\raggedright Mass spectrometry\index{mass spectrometry} & \raggedright Sensitive trace-element assays and high-precision isotope ratios. Local sampling by laser ablation. & \raggedright Sample preparation and material consumption. The sampled region must represent the material of interest. \tabularnewline
\raggedright Negative muons & \raggedright Broad elemental sensitivity and depth-dependent analysis inside intact objects, with selected isotope information and typically negligible residual sample activation. & \raggedright Distributed stopping, photon attenuation, material-dependent response and calibration. Beam access, acquisition time. \tabularnewline
\hline
\end{tabularx}
\end{table}

Access to negative-muon beams is limited, so the expected information must justify the acquisition time and sample-handling requirements (Table~\ref{tab:minimum-experimental-reporting}). A useful proposal therefore starts with the material question, the region to be examined and the precision needed to distinguish the possible answers. These requirements guide the choice of signals, reference materials and complementary measurements. 

Where the material must remain intact and its interior composition matters, negative muons offer a unique combination of non-destructive multi-element analysis\index{non-destructive analysis}, depth resolution and sensitivity to selected isotopes.

\bibliographystyle{vancouver}
\bibliography{chapter_18}

\printindex

\end{document}